\documentclass{IEEEtran} 
\usepackage{amssymb}
\usepackage{amsmath}
\usepackage{algorithm}
\usepackage{algpseudocode}
\usepackage{graphicx}
\usepackage{threeparttable}
\usepackage{tikz}
\usepackage{cite}
\usepackage{xcolor}
\usetikzlibrary{positioning, arrows.meta}

\usepackage[caption=false,font=footnotesize]{subfig}
 \usepackage{booktabs}
 \usepackage[colorlinks=true, 
            linkcolor=black,   
            citecolor=black,  
            urlcolor=black,   
            ]{hyperref}

\algrenewcommand\algorithmicrequire{\textbf{Input:}}
\algrenewcommand\algorithmicensure{\textbf{Output:}}

\begin{document}

\title{Sub-Block Interleaving for Residual Pilot Interference Mitigation in LDPC-Coded Multi-Pilot AFDM Systems}

\author{
Siyuan Huang, Yin Xu,~\IEEEmembership{Senior Member,~IEEE},
Tianyao Ma, Qu Luo,~\IEEEmembership{Member,~IEEE}, Aimin Tang,~\IEEEmembership{Senior Member,~IEEE},
Pei Xiao,~\IEEEmembership{Senior Member,~IEEE}, Dazhi He,~\IEEEmembership{Fellow,~IEEE}, 
and Wenjun Zhang,~\IEEEmembership{Fellow,~IEEE}

\thanks{
This work was presented in part at the 2025 IEEE/CIC International Conference on Communications in China [DOI:10.1109/ICCC65529.2025.11148845]. Siyuan Huang, Yin Xu, Tianyao Ma, Dazhi He, and Wenjun Zhang are with the Cooperative Medianet Innovation Center, Shanghai Jiao Tong University, Shanghai 200240, China (e-mail: \{hsy20030523, xuyin, mty0710, hedazhi, zhangwenjun\}@sjtu.edu.cn). Qu Luo and Pei Xiao are with the 5G and 6G Innovation Centre,
Institute for Communication Systems (ICS), University of Surrey, Guildford GU2 7XH, U.K. (e-mail: \{q.u.luo, p.xiao\}@surrey.ac.uk). Aimin Tang was with the Cooperative Medianet Innovation Center, Shanghai Jiao Tong University, Shanghai 200240, China. He is now with Pengcheng Laboratory, Shenzhen, China (e-mail: tangam@pcl.ac.cn). \textit{(Corresponding author: Yin Xu.)}
}

}

\maketitle

\begin{abstract}
Embedded pilots are widely adopted in affine frequency division multiplexing (AFDM) systems for efficient channel estimation. In doubly dispersive channels, high-power pilot energy spreads onto neighboring data symbols, leaving residual interference after practical estimation and equalization. This paper develops a low-complexity reliability-aware sub-block interleaving framework for 5G New Radio (NR) quasi-cyclic low-density parity-check (QC-LDPC)-coded multi-pilot AFDM systems. A symbol-level interference-to-noise ratio (INR) metric derived from an equivalent receiver model with component-wise variance normalization identifies data-symbol positions vulnerable to residual pilot interference, while a protograph extrinsic information transfer (P-EXIT)-based sensitivity analysis ranks the robustness of transmitted QC-LDPC sub-blocks. The framework combines this robustness ranking with INR-based or pilot-window-based position prioritization via an invertible permutation. The two realizations are a channel state information (CSI)-based metric scheme that adapts to the channel-dependent INR pattern and an instantaneous-CSI-free window scheme that avoids online INR evaluation and CSI feedback. Both preserve standard LDPC encoding and decoding without extra pilots or guard resources. Simulations show that the INR metric captures the main high-interference regions and confirm the validity of the P-EXIT-based sub-block robustness ranking. At a block error rate (BLER) of \(10^{-3}\), the two schemes provide
signal-to-noise ratio (SNR) gains of up to \(0.9\) and \(0.7\) dB over no interleaving, respectively. They outperform degree-based interleaving across normalized mean-square error (NMSE) levels and coded data-symbol lengths while avoiding the guard-interval (GI) penalty in normalized effective throughput.
\end{abstract}


\IEEEpeerreviewmaketitle

\section{Introduction}
\subsection{Background}
\IEEEPARstart{N}ext-generation wireless networks are expected to support reliable and low-latency transmission in emerging high-mobility applications, such as vehicular communications, high-speed railways, unmanned aerial vehicles (UAVs), and low-Earth-orbit (LEO) satellite links~\cite{ref1}. In these scenarios, severe Doppler shifts and rapid channel variations make the channels strongly doubly dispersive, imposing stringent robustness requirements on physical-layer waveform design. This has motivated renewed interest in waveform designs tailored to
high-mobility and doubly dispersive channels, with chirp-based multicarrier schemes emerging as a representative direction~\cite{ref19,ref20,ref_chirp_survey}.

Among the candidate waveforms, affine frequency division multiplexing (AFDM) has attracted increasing attention. AFDM is built on the discrete affine Fourier transform (DAFT), which introduces tunable chirp parameters into the signal representation, thereby enabling flexible adaptation to delay–Doppler dispersion characteristics \cite{ref2}. Compared with orthogonal frequency division multiplexing (OFDM), which is highly sensitive to Doppler-induced inter-carrier interference, AFDM achieves superior robustness under pronounced delay–Doppler dispersion, making it a promising solution for high-mobility transmission \cite{ref3}. Moreover, by tuning the chirp parameters, AFDM generalizes OFDM
and orthogonal chirp division multiplexing (OCDM) as special cases, offering a unified waveform framework \cite{ref2}, \cite{ref7}. Another prominent waveform, orthogonal time frequency space (OTFS), multiplexes information symbols over the delay–Doppler domain to exploit the quasi-static channel structure under doubly dispersive channels and has been extensively studied in this context \cite{ref6}. A recent study has systematically compared AFDM with OTFS in terms of signal representation, receiver complexity, and applicable scenarios~\cite{ref9}. The study indicates that AFDM can achieve comparable or even superior performance while benefiting from a more flexible transceiver structure.

\subsection{Related Work}
To date, AFDM has been investigated along several directions, including
multiple access, integrated sensing and communication (ISAC), index
modulation (IM), peak-to-average power ratio (PAPR) reduction,
chirp-parameter optimization, and receiver design. For multiple access,
AFDM has been combined with sparse code multiple access (SCMA) to support
massive connectivity in high-mobility channels~\cite{ref5}, and affine
frequency division multiple access has been developed through DAFT-domain
spreading~\cite{ref_afdma}. For ISAC, AFDM ambiguity-function analysis and
angle--delay--Doppler estimation have been studied for sensing-assisted
doubly dispersive scenarios~\cite{ref19,ref20,ref_isac_af,ref_isac_add}.
Other developments include AFDM with IM for full-diversity transmission and
low-complexity detection~\cite{ref4}, adaptive unequal error protection for index and symbol bits~\cite{ref_ldpc_uep_afdm_im}, multi-antenna and spatial-modulation
extensions~\cite{ref17}, pre-chirp-domain IM~\cite{ref22}, PAPR reduction
through pre-chirp selection~\cite{ref_papr_gps}, chirp-parameter selection
under minimum mean-square error (MMSE) equalization~\cite{ref_chirp_param},
and learning- or graph-based low-complexity receiver design~\cite{ref_dl_ep,ref_jsg}.
These studies have broadened the AFDM framework, whereas reliable coded
transmission under practical pilot-aided reception remains less explored.

Reliable AFDM transmission relies on accurate channel state information
(CSI), for which pilot-aided channel estimation remains the dominant
approach. Existing studies have developed estimation frameworks ranging from single-pilot to multi-pilot designs for doubly dispersive channels~\cite{ref11,ref15}. However, due to
the energy-spreading structure of the AFDM effective channel, high-power
pilots inevitably leak into nearby data-symbol positions. Practical channel
estimation and one-shot pilot cancellation cannot fully remove this
pilot-induced interference, leaving residual disturbance at the detector
input and degrading the reliability of detected data symbols. This effect is
governed by a pilot-power tradeoff: increasing the pilot power improves
channel estimation accuracy but strengthens interference leakage, whereas
reducing the pilot power alleviates leakage at the expense of estimation
accuracy. The problem becomes more pronounced in multi-pilot settings, where
several pilot-spreading neighborhoods may simultaneously affect data
transmission.

A direct way to suppress pilot--data coupling is to reserve guard intervals
(GIs) around each pilot, at the cost of explicit overhead that increases with
the number of pilots~\cite{ref2}. To reduce this overhead, receiver-side
solutions couple channel estimation, interference suppression, and
data detection. Representative approaches include exploiting interference
position indices~\cite{ref13}, using superimposed pilots with iterative
estimators or detectors in AFDM and related delay--Doppler
waveforms~\cite{ref14,ref37}, and iteratively refining
multi-pilot channel estimates under fractional-Doppler spreading~\cite{ref15}.
In multiple-input multiple-output AFDM (MIMO-AFDM) systems, Doppler-induced interference can be further intensified,
and the receiver complexity required for reliable detection grows
substantially~\cite{ref16}. Linear MMSE (LMMSE) equalizers are widely adopted owing to
their low complexity~\cite{ref18}, but residual pilot interference distorts
the effective noise statistics and may produce unreliable soft information.
More sophisticated iterative soft equalization and decoding or soft-feedback
receivers can partly compensate for such impairments, at the price of
additional iteration overhead and convergence constraints~\cite{ref21,Chen2026SFD}.
Similar issues also arise in other delay--Doppler waveforms. For example,
reducing pilot-protection overhead in OTFS can introduce data interference
during channel estimation~\cite{ref23}, while large delay spread complicates
OTFS channel estimation and detection~\cite{ref38}. For coded AFDM systems,
turbo equalization for Polar-AFDM alternates between soft equalization and
decoding to refine symbol estimates; nevertheless, it remains an iterative joint-reception approach and therefore inherits the associated
computational burden and convergence constraints~\cite{ref35}.

GI-based protection and iterative receiver processing can mitigate
pilot--data coupling, but they consume explicit guard resources or
introduce high computational complexity and processing latency. This motivates a complementary coding-layer perspective: residual interference that remains after receiver processing appears at the decoder
input as position-dependent soft reliability. The reliability mismatch
between coded bits and bit-channel reliabilities has been studied in
bit-interleaved coded modulation (BICM) and unequal error protection (UEP)
systems. Representative coding-layer approaches for low-density
parity-check (LDPC)-coded BICM include delayed BICM and
density-evolution-based code optimization, which aim to align
unequal bit-channel reliabilities with code-domain protection
levels~\cite{ref28,ref39}. In 5G New Radio (NR), LDPC codes adopt a quasi-cyclic (QC)
protograph structure, which naturally supports sub-block-level operations
without changing the standard encoding and decoding pipeline~\cite{ref24,ref25}.
Related assignment principles have also been used in shaped bit-metric
decoding with protograph-based LDPC codes~\cite{ref32}. However, these
studies usually assume that the unequal-reliability pattern is fixed or
slowly varying, as it is mainly determined by constellation labeling,
distribution shaping, code structure, or service-layer partitioning. In
multi-pilot AFDM with high-power embedded pilots, by contrast, unreliable
coded-bit positions are induced by residual pilot interference after practical
channel estimation and equalization, and therefore vary with the channel
realization, pilot placement, and receiver processing. Coding-layer treatment
of this dynamic receiver-induced reliability distortion remains largely
unexplored, especially when explicit guard-resource overhead is to be avoided.

\subsection{Motivation and Contributions}
Motivated by the above observations, this paper considers LDPC-coded multi-pilot AFDM transmission with pilot-aided channel estimation and data detection, where high-power pilots are embedded without GI-based pilot--data isolation. In this setting, practical channel estimation and pilot cancellation leave spatially non-uniform residual pilot interference, whose impact on coded-bit reliability depends on the pilot configuration, estimation accuracy, and receiver processing. This motivates a coding-layer mitigation framework that identifies vulnerable data-symbol positions under the adopted receiver model, evaluates the robustness of QC-LDPC sub-blocks, and maps more robust sub-blocks to coded-bit positions affected by stronger pilot-induced reliability degradation through an invertible permutation. The protograph structure of 5G NR QC-LDPC codes provides a standard-compatible sub-block granularity for this design without modifying the core decoder~\cite{ref24,ref25}. Since the proposed framework only permutes coded bits over the existing data-symbol positions, it preserves the GI-free frame structure and introduces no additional pilots or guard resources, while maintaining low implementation complexity. Compared with our preliminary conference study~\cite{ref33}, which
considered a single-pilot setting, the present work extends the framework
to multi-pilot transmission, derives analytical metrics for position
reliability and sub-block sensitivity, introduces an
instantaneous-CSI-free realization, and substantially broadens model and
link-level validation.

The main contributions of this paper are summarized as follows:
\begin{itemize}
  \item We establish a residual pilot-interference model for multi-pilot AFDM systems and develop a symbol-level interference-to-noise ratio (INR) metric. Specifically, the residual interference induced by channel estimation errors is incorporated into an equivalent noise-plus-interference variance model at the receiver. Building on an equivalent model with component-wise variance normalization and the associated LMMSE detector, the proposed INR metric characterizes the strength and spatial distribution of residual pilot interference across symbol positions. Its effectiveness for position prioritization is validated using
simulated post-equalization reliability.

  \item To support reliability matching in LDPC-coded AFDM, we introduce a protograph extrinsic information transfer (P-EXIT)-based sub-block sensitivity metric for 5G NR QC-LDPC codes and derive the corresponding robustness ranking of transmitted sub-blocks. This ranking identifies the transmitted sub-blocks most robust to pilot-induced reliability degradation, thereby establishing an explicit link between the channel-dependent interference pattern and the code-domain protection structure. By validating this ranking across different code and decoder configurations and comparing it with the base-graph variable-node (VN) degree, we further demonstrate that the required robustness assignment cannot be fully captured by a simple degree-based heuristic.

  \item We establish a low-overhead reliability-aware interleaving framework that combines vulnerable-position prioritization with
  P-EXIT-based sub-block ranking through an invertible permutation. The CSI-based realization constructs the INR ranking from sparse CSI feedback. The instantaneous-CSI-free realization instead uses pilot windows to avoid online INR evaluation and feedback. Neither requires additional pilot or guard resources. We characterize the associated computational complexity and CSI-feedback requirements. Simulations at the reported effective-channel normalized mean-square error (NMSE) levels and with a practical estimator demonstrate block error rate (BLER) gains over no and random interleaving and higher normalized effective throughput than GI-based protection.
\end{itemize}

\subsection{Organization}
The rest of this paper is organized as follows. Section~\ref{2} reviews the necessary background on AFDM and QC-LDPC codes. Section~\ref{3} develops the equivalent interference model and the symbol-level INR metric. Section~\ref{4} introduces the P-EXIT-based sub-block sensitivity analysis and the reliability-aware interleaving framework, including its CSI-based and instantaneous-CSI-free realizations, followed by complexity and overhead discussions. Section~\ref{5} presents numerical simulation results, and Section~\ref{6} concludes the paper.

\section{Preliminaries}
\label{2}

\subsection{AFDM}
\label{2A}
This section first presents the digital implementation of AFDM systems. Let \(N\) denote the number of AFDM subcarriers, and let the DAFT-domain transmit symbol vector be \(\mathbf{x}\in\mathbb{C}^{N\times 1}\).

The DAFT matrix is expressed in the standard chirp-based factorized form.
Specifically, let \(c_1\) and \(c_2\) denote the two AFDM chirp parameters,
let $\mathbf{F}$ denote the normalized discrete Fourier transform (DFT) matrix with
$\big[\mathbf{F}\big]_{m,n}=\frac{1}{\sqrt{N}}e^{-j\frac{2\pi}{N}mn}$,
and let $\mathbf{\Lambda}_c$ be the diagonal chirp matrix with its \(n\)th diagonal entry given by
$\big[\mathbf{\Lambda}_c\big]_{n,n}=e^{-j2\pi c n^2}$.
With these definitions, the DAFT matrix is given by~\cite{ref2}
\begin{equation}
\mathbf{A}=\mathbf{\Lambda}_{c_2}\mathbf{F}\mathbf{\Lambda}_{c_1}.
\end{equation}
Since \(\mathbf{A}\) is unitary, \(\mathbf{A}^{-1}=\mathbf{A}^{\mathrm{H}}\).
The time-domain transmit vector is obtained by applying the inverse DAFT
(IDAFT), i.e.,
\begin{equation}
\mathbf{s}=\mathbf{A}^{\mathrm{H}}\mathbf{x}
=\mathbf{\Lambda}_{c_1}^{\mathrm{H}}\mathbf{F}^{\mathrm{H}}
\mathbf{\Lambda}_{c_2}^{\mathrm{H}}\mathbf{x}.
\end{equation}

In an AFDM system, a chirp-periodic prefix (CPP) is employed to combat
multipath propagation and convert linear convolution into circular
convolution. Let \(s[n]\) denote the \(n\)th entry of \(\mathbf{s}\), and let
\(L_{\mathrm{cp}}\) denote the CPP length. The CPP-extended transmit sequence
\(\tilde{s}[n]\) satisfies \(\tilde{s}[n]=s[n]\) for
\(n=0,1,\ldots,N-1\), while the prefix samples are defined as
\begin{equation}
\tilde{s}[n]=s[N+n]e^{-j2\pi c_1\left(N^2+2Nn\right)},\quad
n=-L_{\mathrm{cp}},\ldots,-1.
\end{equation}

Assuming that the CPP length exceeds the maximum channel delay
spread, after CPP removal the received time-domain vector
\(\mathbf{r}\in\mathbb{C}^{N\times 1}\) can be expressed as
\begin{equation}
\mathbf{r}=\mathbf{H}_{\mathrm{ch}}\mathbf{s}+\mathbf{w},
\end{equation}
where \(\mathbf{H}_{\mathrm{ch}}\in\mathbb{C}^{N\times N}\) denotes the
time-domain channel matrix, \(\mathbf{w}\sim\mathcal{CN}(\mathbf{0},N_0\mathbf{I})\),
and \(\mathbf{I}\) is the \(N\times N\) identity matrix.
Consider a \(P\)-path doubly-dispersive channel, where the \(i\)th path has
complex gain \(h_i\), integer delay \(l_i\) in samples, and normalized
Doppler shift \(f_i\) with respect to the sampling rate. We further define the
Doppler shift normalized by the subcarrier spacing as
\(\nu_i=Nf_i=\alpha_i+a_i\), with \(-\tfrac{1}{2}<a_i\le \tfrac{1}{2}\),
where \(\alpha_i\) and \(a_i\) denote the integer Doppler index and the
fractional Doppler component, respectively.

After CPP removal, the time-domain channel matrix is written as~\cite{ref2}
\begin{equation}
\mathbf{H}_{\mathrm{ch}}
=\sum_{i=1}^{P}
h_i\,\mathbf{\Gamma}_{\mathrm{CPP},i}
\mathbf{\Delta}_{f_i}\mathbf{\Pi}^{\,l_i}.
\label{eq:Hch_decomp}
\end{equation}
In the \(i\)th path contribution, \(\mathbf{\Pi}^{\,l_i}\) represents the
delay of \(l_i\) samples, \(\mathbf{\Delta}_{f_i}\) represents the Doppler
phase rotation, and \(\mathbf{\Gamma}_{\mathrm{CPP},i}\) represents the CPP
phase factor. The forward cyclic-shift matrix \(\mathbf{\Pi}\) is defined
with its entry in the \(p\)th row and \(q\)th column given by
\begin{equation}
\big[\mathbf{\Pi}\big]_{p,q}=
\begin{cases}
1, & p\equiv q+1 \pmod{N},\\
0, & \text{otherwise}.
\end{cases}
\end{equation}
The Doppler phase matrix in \eqref{eq:Hch_decomp} is given by
\begin{equation}
\mathbf{\Delta}_{f_i}
=\mathrm{diag}\!\left(e^{-j2\pi f_i n}\right)_{n=0}^{N-1}
=\mathrm{diag}\!\left(e^{-j\frac{2\pi}{N}\nu_i n}\right)_{n=0}^{N-1}.
\end{equation}
The CPP phase matrix in \eqref{eq:Hch_decomp} is given by
\begin{equation}
\mathbf{\Gamma}_{\mathrm{CPP},i}
=\mathrm{diag}\!\left(
\begin{cases}
e^{-j2\pi c_1\left(N^2-2N(l_i-n)\right)}, & n<l_i,\\
1, & n\ge l_i
\end{cases}
\right)_{n=0}^{N-1}.
\end{equation}
This phase factor is nontrivial only for the samples wrapped from the prefix
portion. When \(2Nc_1\in\mathbb{Z}\) and \(c_1N^2\in\mathbb{Z}\), it becomes
one, so the CPP reduces to the conventional cyclic prefix and
\(\mathbf{\Gamma}_{\mathrm{CPP},i}=\mathbf{I}\).

At the receiver, applying the DAFT to \(\mathbf{r}\) yields the DAFT-domain
observation \(\mathbf{y}\in\mathbb{C}^{N\times 1}\) as
\begin{equation}
\mathbf{y}
=\mathbf{A}\mathbf{r}
=\mathbf{H}_{\mathrm{eff}}\mathbf{x}+\tilde{\mathbf{w}},
\label{eq:afdm_y}
\end{equation}
where \(\tilde{\mathbf{w}}=\mathbf{A}\mathbf{w}\), and
\(\mathbf{H}_{\mathrm{eff}}\triangleq
\mathbf{A}\mathbf{H}_{\mathrm{ch}}\mathbf{A}^{\mathrm{H}}\) denotes the
DAFT-domain effective channel matrix.

\begin{figure}[t]
    \centering
    \includegraphics[width=0.48\columnwidth]{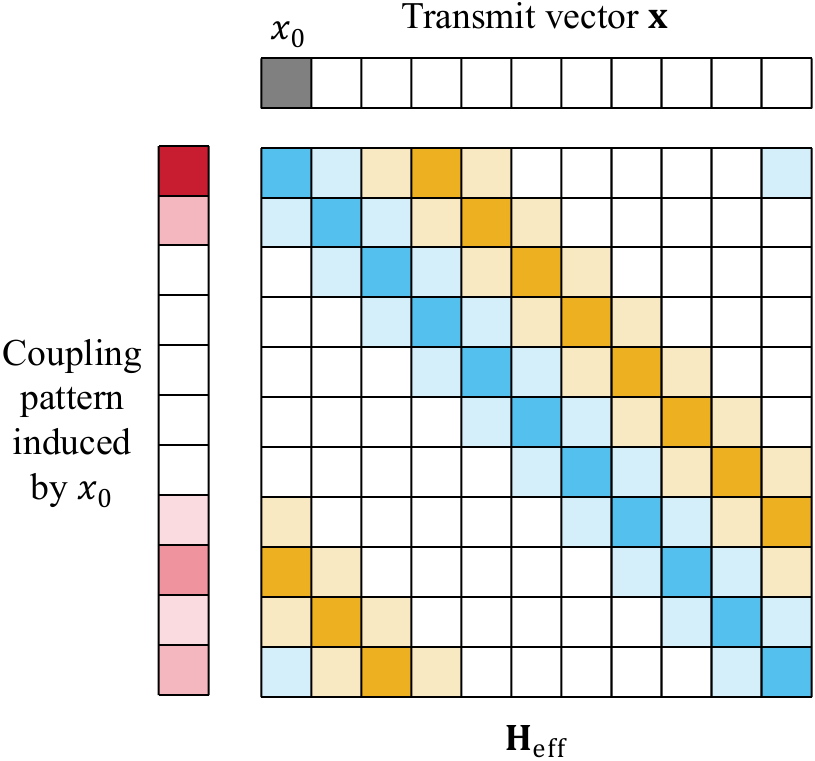}
    \caption{Banded spreading structure of $\mathbf{H}_{\mathrm{eff}}$ and the local coupling pattern induced by $x[0]$ in a two-path AFDM system.}
\label{fig:pilot_spread_single}
\end{figure}

A key advantage of AFDM is its ability to exploit channel diversity over doubly dispersive channels. In the DAFT domain, each propagation path contributes a band-diagonal component to the effective channel matrix. However, when fractional Doppler is present ($a_i\neq 0$), the corresponding spreading pattern is no longer aligned with the discrete grid, leading to local off-grid energy spreading in $\mathbf{H}_{\mathrm{eff}}$. This banded spreading structure and the corresponding local coupling pattern
induced by the first transmit symbol \(x[0]\) are conceptually illustrated
in Fig.~\ref{fig:pilot_spread_single}.

\subsection{Multi-Pilot Configuration and Linear Equalization}
\label{2B}
Embedded-pilot channel estimation is widely adopted in AFDM systems
to obtain channel information for data detection~\cite{ref11,ref15}. However,
due to the off-diagonal coupling structure of
\(\mathbf{H}_{\mathrm{eff}}\), pilot--data coupling naturally arises in the
DAFT domain, especially under high-mobility channels with pronounced
fractional-Doppler components.

\begin{figure}[!t]
    \centering
    \includegraphics[width=0.95\columnwidth]{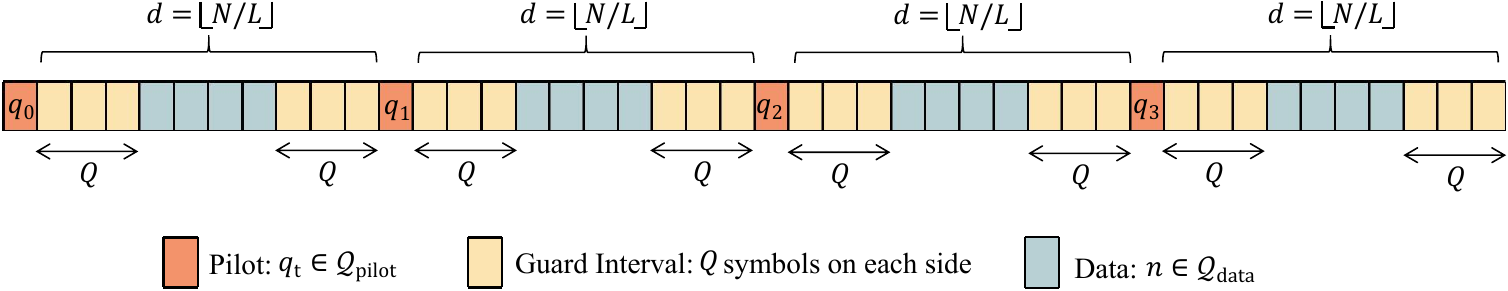}
    \caption{Illustration of the pilot and GI layout. The \(L\)
    pilots are placed at \(q_t\in\mathcal{Q}_{\mathrm{pilot}}\) with spacing
    \(d=\lfloor N/L\rfloor\). For the GI-based baseline, \(Q\) guard positions
    are inserted on each side of every pilot, increasing the block length from
    \(N=N_{\mathrm d}+L\) to \(N_{\mathrm{GI}}=N+2QL\).}
    \label{fig:pilot_gi}
\end{figure}

Consider an AFDM block of length \(N\) with \(L\) embedded pilots
\((L\ll N)\). We consider two frame structures: the GI-free frame used by the
proposed schemes and the GI-based protection baseline, as illustrated in
Fig.~\ref{fig:pilot_gi}. Let
\(\mathcal{Q}_{\mathrm{pilot}}\subset\{0,1,\ldots,N-1\}\) denote the pilot
index set. The pilots are dispersed in the DAFT domain according to
\begin{equation}
\mathcal{Q}_{\mathrm{pilot}}
=\bigl\{q_t=(q_0+t d)\bmod N,\; t=0,1,\ldots,L-1\bigr\},
\end{equation}
where \(q_0\) is the starting index and \(d=\lfloor N/L\rfloor\) is the pilot
spacing. Under equal-power pilot transmission, the \(t\)th embedded pilot is
given by
\begin{equation}
x[q_t]=\sqrt{P_p}\,z_t,\qquad |z_t|=1,\quad t=0,1,\ldots,L-1,
\end{equation}
where \(P_p\) is the power of each pilot symbol and \(z_t\) is a
unit-modulus phase factor. The corresponding pilot-power vector is given by
\begin{equation}
\mathbf{p}\triangleq
\big[|x[q_0]|^2,\ldots,|x[q_{L-1}]|^2\big]^{\mathsf{T}}
=P_p\mathbf{1}_L .
\label{eq:pilot_power_vec}
\end{equation}
Accordingly, the aggregate pilot energy in one AFDM block is given by
\begin{equation}
P_{\mathrm{p,tot}}\triangleq
\sum_{t=0}^{L-1}|x[q_t]|^2=LP_p.
\label{eq:total_pilot_energy}
\end{equation}
It is held fixed across multi-pilot configurations. Hence,
\(P_p=P_{\mathrm{p,tot}}/L\) for equal-power pilots.

In the following, we detail the pilot and GI allocation in the DAFT
domain. Specifically, the GI-free frame excludes only the pilot positions
from data transmission. Thus,
\(\mathcal{Q}_{\mathrm{data}}=\{0,\ldots,N-1\}\setminus
\mathcal{Q}_{\mathrm{pilot}}\) denotes the set of subcarriers for data
transmission, and
\(N_{\mathrm d}\triangleq|\mathcal{Q}_{\mathrm{data}}|\). In the GI-based
baseline, \(Q\) guard positions are inserted on each side of every pilot to
isolate data symbols from the dominant pilot-spreading neighborhoods,
increasing the block length from \(N=N_{\mathrm d}+L\) to
\(N_{\mathrm{GI}}=N+2QL\).

The guard width is characterized by the equivalent spreading width
\begin{equation}
Q=(l_{\max}+1)\bigl(2(k_{\max}+k_\nu)+1\bigr)-1,
\label{eq:gi_width}
\end{equation}
where \(l_{\max}=\max_i l_i\) is the maximum discrete delay,
\(k_{\max}\triangleq\max_i|\alpha_i|\) denotes the maximum integer-Doppler
magnitude, and \(k_\nu\) is a fractional-Doppler spreading margin. Both
schemes follow the same parameter-setting rules. All block-length-dependent
quantities, including \(c_1\), the DAFT/IDAFT matrices, the effective channel,
the symbol indices, and the LMMSE detector, are determined using \(N\) for
the GI-free scheme and \(N_{\mathrm{GI}}\) for the GI-based baseline, while
\(c_2\) remains unchanged.

At the receiver, pilot observations are used to obtain the effective-channel
estimate, denoted by \(\widehat{\mathbf{H}}_{\mathrm{eff}}\).\footnote{This
paper focuses on the mitigation of residual pilot interference, while the
detailed design of the pilot-aided channel estimator is beyond the scope of
this work.} The corresponding estimation error is expressed as
\begin{equation}
\Delta\mathbf{H}_{\mathrm{eff}}
\triangleq
\mathbf{H}_{\mathrm{eff}}-\widehat{\mathbf{H}}_{\mathrm{eff}}.
\label{eq:Heff_err}
\end{equation}
The error model used to characterize
\(\Delta\mathbf{H}_{\mathrm{eff}}\) is specified in Section~\ref{3A}.

Using \(\widehat{\mathbf{H}}_{\mathrm{eff}}\), LMMSE equalization is widely
used because of its moderate complexity and robust performance~\cite{ref18}.
For the spatially white-noise case with a unit symbol-energy prior, a
conventional LMMSE equalizer can be written as
\begin{equation}
\mathbf{G}_{0}=\widehat{\mathbf{H}}_{\mathrm{eff}}^{\mathrm{H}}
\Big(\widehat{\mathbf{H}}_{\mathrm{eff}}
\widehat{\mathbf{H}}_{\mathrm{eff}}^{\mathrm{H}}+N_0\mathbf{I}\Big)^{-1},
\end{equation}
where \(N_0\) is the noise variance and \(\mathbf{I}\) is the \(N\times N\)
identity matrix. In the presence of high-power pilots and imperfect channel
estimation, however, residual pilot interference and estimation-error-induced
terms render the equivalent disturbance spatially non-uniform across
observation positions. This motivates the component-wise variance-normalized LMMSE model developed
in Section~\ref{3B}, where the position-dependent disturbance variance and
the data-symbol energy prior are explicitly incorporated for soft detection.

\subsection{5G NR LDPC Codes with QC Structure and UEP Characteristics}
\label{2C}

In the 3rd Generation Partnership Project (3GPP) standard TS~38.212, QC-structured 5G NR LDPC codes are adopted for
data-channel coding~\cite{ref24}. The standard specifies two base graphs
(BG1/BG2) and the corresponding base matrix
\(\mathbf{B}\in\mathbb{Z}^{M_b\times N_b}\), whose rows and columns
represent check-node (CN) types and VN types, respectively. A non-negative
entry \(b_{i,j}\ge 0\) corresponds to an edge whose lifted submatrix is the
identity matrix cyclically shifted by \(b_{i,j}\) positions, whereas
\(b_{i,j}=-1\) corresponds to the absence of an edge. With lifting factor
\(Z\), \(\mathbf{B}\) is expanded into the block-structured parity-check
matrix \(\mathbf{H}\in\{0,1\}^{(M_bZ)\times(N_bZ)}\), with the
\((i,j)\)th block given by
\begin{equation}
\mathbf{H}_{i,j}=
\begin{cases}
\mathbf{0}_{Z\times Z}, & b_{i,j}=-1,\\
\mathbf{P}_Z\!\left(b_{i,j}\right), & b_{i,j}\ge 0,
\end{cases}
\end{equation}
where \(\mathbf{P}_Z(s)\) denotes the \(Z\times Z\) circulant permutation
matrix with shift \(s\). For a codeword
\(\mathbf{c}\in\{0,1\}^{N_{\mathrm c}}\), \(N_{\mathrm c}=N_bZ\), the
parity-check constraint is expressed as
\begin{equation}
\mathbf{H}\mathbf{c}^{\mathsf{T}}=\mathbf{0}.
\end{equation}

The connectivity structure of \(\mathbf{H}\) can be visualized by a Tanner
graph, in which VNs correspond to coded bits, CNs correspond to
parity-check constraints, and an edge connects the \(j\)th VN to the \(i\)th
CN whenever \([\mathbf{H}]_{i,j}\ne 0\). Belief propagation (BP) decoding
iteratively exchanges messages along these edges and produces a posteriori
log-likelihood ratios (LLRs). In the base-matrix representation, the VN degree of
the \(j\)th VN type is given by
\begin{equation}
d_v(j)\triangleq
\left|\left\{ i\,:\, b_{i,j}\ge 0 \right\}\right|.
\end{equation}

\begin{figure}[t]
    \centering
    \includegraphics[width=0.62\columnwidth]{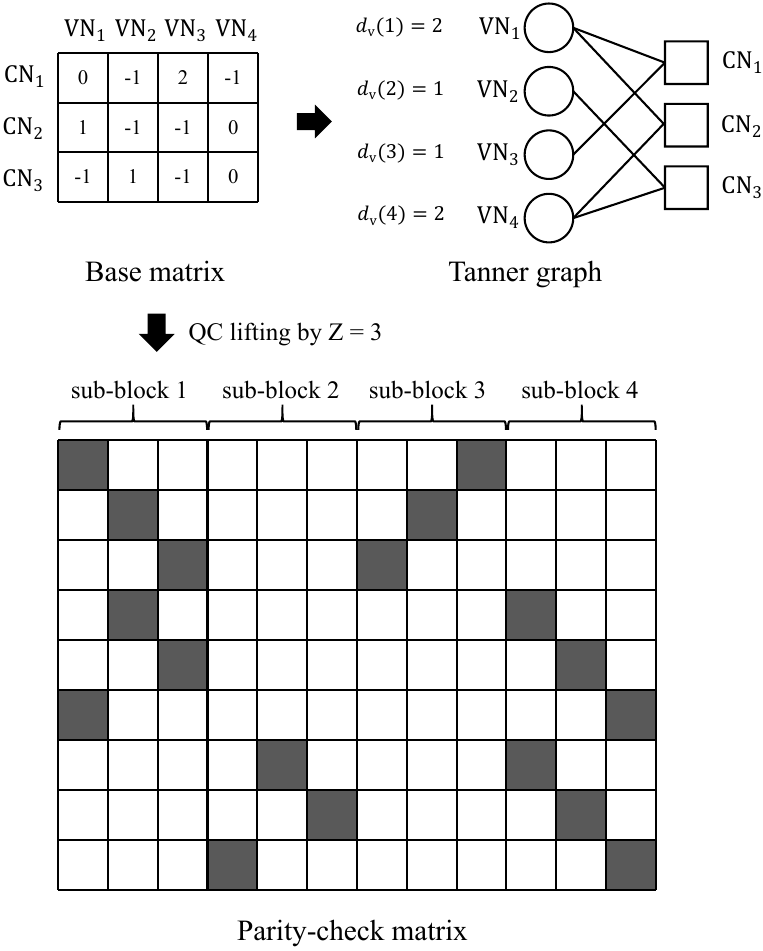}
    \caption{Relationship among the base matrix, Tanner graph, and QC-lifted
    parity-check matrix. After QC lifting by factor \(Z\), each base-matrix
    column expands into one block column of length \(Z\), which defines one
    coded-bit sub-block. The proposed interleaving operates on the transmitted
    sub-blocks.}
    \label{fig:bg_tanner_vndeg}
\end{figure}

The QC structure naturally induces the sub-block granularity used throughout
this paper. As illustrated in Fig.~\ref{fig:bg_tanner_vndeg}, each
base-matrix column corresponds to one VN type and, upon QC lifting, expands
into one block column of length \(Z\). This block column is referred to as
one coded-bit sub-block, which inherits the corresponding base-graph VN
degree \(d_v(j)\). After puncturing or rate matching, the proposed
interleaving schemes operate only on transmitted sub-blocks at the QC
block-column granularity.

\begin{figure*}[!t]
    \centering
    \includegraphics[width=0.6\textwidth]{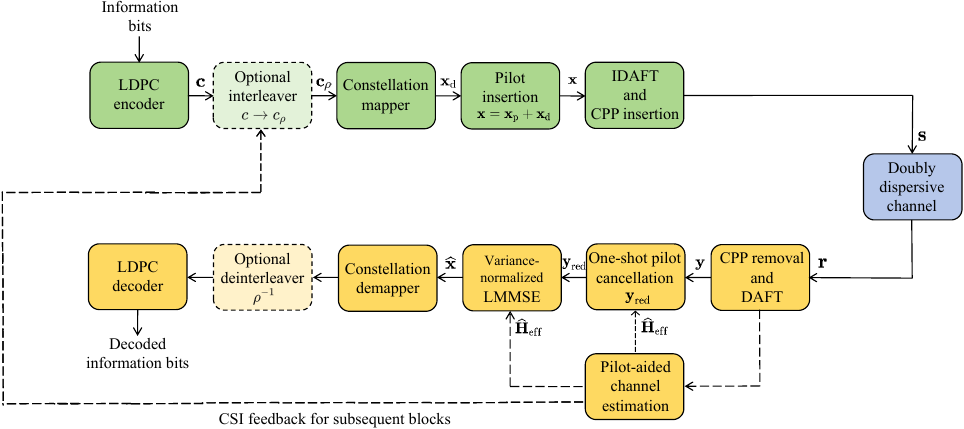}
    \caption{Signal processing chain of the LDPC-coded multi-pilot AFDM system. Dashed blocks denote the proposed coding-layer interleaver and
    deinterleaver. For the CSI-based metric scheme, the dashed feedback path conveys the CSI used to construct the permutation for subsequent blocks within the same coherence interval. This path is omitted in the instantaneous-CSI-free window scheme.}
    \label{fig:system_chain}
\end{figure*}

The overall processing chain of the
LDPC-coded multi-pilot AFDM system is illustrated in Fig.~\ref{fig:system_chain}, where the dashed blocks indicate the
proposed coding-layer interleaving and deinterleaving operations. At the
receiver side, the LMMSE-based soft detector outputs bit-level LLRs of the
transmitted coded bits, which are deinterleaved before being fed into the
LDPC decoder.

Although transmitted coded-bit sub-blocks have the same lifted length \(Z\),
their decoding reliabilities need not be identical, because the corresponding
VN types can exhibit different protograph connectivity~\cite{ref29}.
Sub-blocks with larger VN degrees can collect more incoming CN messages,
while the surrounding cycle structure further affects the independence and
evolution of the exchanged messages. This structural diversity motivates the
sub-block robustness ranking and reliability matching developed in
Section~\ref{4}.

\section{Equivalent Interference Modeling and Symbol-Level INR Metric}
\label{3}

This section develops the equivalent-interference model and the symbol-level
INR metric used for the proposed interleaving design. Following the processing
flow in Fig.~\ref{fig:system_chain}, we first characterize the
pilot-cancelled observation after one-shot pilot cancellation, where
channel-estimation errors, residual pilot leakage, and data-induced
self-interference are jointly captured. Based on this model, we derive an INR metric under component-wise variance-normalized LMMSE detection to rank data-symbol positions by
pilot-induced reliability degradation.

\subsection{Residual Pilot-Interference Modeling}
\label{3A}

Using the DAFT-domain input--output model in~\eqref{eq:afdm_y}, the
transmit vector under the multi-pilot configuration in Section~\ref{2B} is
written as
\begin{equation}
\mathbf{x}=\mathbf{x}_{\mathrm{p}}+\mathbf{x}_{\mathrm{d}},
\label{x=xp+xd}
\end{equation}
where \(\mathbf{x}_{\mathrm{p}}\) and \(\mathbf{x}_{\mathrm{d}}\) denote the
pilot and data components, respectively.

Pilot-aided channel estimation provides the effective-channel estimate
\(\widehat{\mathbf{H}}_{\mathrm{eff}}\), with the estimation error
\(\Delta\mathbf{H}_{\mathrm{eff}}\) expressed in~\eqref{eq:Heff_err}.

Prior to data detection, the receiver performs one-shot pilot cancellation
by linearly reconstructing the pilot contribution from
\(\widehat{\mathbf{H}}_{\mathrm{eff}}\) and subtracting it from the
observation. The resulting pilot-cancelled observation is given by
\begin{equation}
\mathbf{y}_{\mathrm{red}}\triangleq
\mathbf{y}-\widehat{\mathbf{H}}_{\mathrm{eff}}\mathbf{x}_{\mathrm{p}}.
\label{y_red}
\end{equation}

Substituting~\eqref{eq:Heff_err} and~\eqref{x=xp+xd} into~\eqref{y_red}
gives
\begin{equation}
\begin{aligned}
\mathbf{y}_{\mathrm{red}}
&=\widehat{\mathbf{H}}_{\mathrm{eff}}\mathbf{x}_{\mathrm{d}}
+\Delta\mathbf{H}_{\mathrm{eff}}\mathbf{x}_{\mathrm{p}}
+\Delta\mathbf{H}_{\mathrm{eff}}\mathbf{x}_{\mathrm{d}}
+\tilde{\mathbf{w}},
\end{aligned}
\label{eq:yred_expanded}
\end{equation}
where \(\Delta\mathbf{H}_{\mathrm{eff}}\mathbf{x}_{\mathrm{p}}\) and
\(\Delta\mathbf{H}_{\mathrm{eff}}\mathbf{x}_{\mathrm{d}}\) are the residual
pilot interference and data-induced self-interference, respectively.
Together with thermal noise, these terms jointly govern the equivalent
noise-plus-interference statistics for subsequent soft detection.

Pilot-aided channel estimation is commonly characterized by its NMSE, since the detailed error statistics depend on the
specific estimator and channel realization. We therefore parameterize the
overall estimation accuracy by
\begin{equation}
\mathrm{NMSE}\triangleq
\frac{\mathbb{E}\{\|\Delta\mathbf{H}_{\mathrm{eff}}\|_F^2\}}
{\mathbb{E}\{\|\mathbf{H}_{\mathrm{eff}}\|_F^2\}} .
\label{eq:nmse_def}
\end{equation}
The NMSE specifies the average estimation-error energy relative to the
effective-channel energy, while the spatial distribution of
\(\Delta\mathbf{H}_{\mathrm{eff}}\) is modeled below according to the AFDM
effective-channel structure.

In AFDM receivers, the effective channel can be obtained from estimated path
parameters or from DAFT-domain pilot observations~\cite{ref11,ref15}. The resulting estimation errors propagate through
the AFDM effective-channel structure and therefore lead to spatially
non-uniform uncertainty in \(\Delta\mathbf{H}_{\mathrm{eff}}\). Accordingly,
we use a variance-matched local error model, with the entry-wise error power
given by
\begin{equation}
\mathbb{E}\!\left\{\big|[\Delta\mathbf{H}_{\mathrm{eff}}]_{m,q}\big|^2
\,\big|\, [\widehat{\mathbf{H}}_{\mathrm{eff}}]_{m,q}\right\}
= \mathrm{NMSE}\,\big|[\widehat{\mathbf{H}}_{\mathrm{eff}}]_{m,q}\big|^2 .
\label{E_NMSE}
\end{equation}
This variance-domain approximation preserves the spatially non-uniform
error powers required for metric construction but does not provide an
exact or estimator-specific statistical characterization. Its
applicability to errors generated by a practical multi-pilot estimator is
evaluated in Section~\ref{5}.

We define the equivalent noise-plus-interference term as
\begin{equation}
\tilde{\mathbf{w}}_{\mathrm{eq}}
\triangleq \Delta\mathbf{H}_{\mathrm{eff}}\mathbf{x}_{\mathrm{p}}
+\Delta\mathbf{H}_{\mathrm{eff}}\mathbf{x}_{\mathrm{d}}
+\tilde{\mathbf{w}}.
\label{eq:weq_def}
\end{equation}
Because of residual pilot interference and data-induced self-interference,
\(\tilde{\mathbf{w}}_{\mathrm{eq}}\) exhibits non-uniform variance across
observation entries. We therefore characterize this non-uniformity through
per-component disturbance variances. For the \(m\)th observation entry, we define
\begin{equation}
\sigma_w[m]\triangleq
\mathbb{E}\!\left\{|\tilde{w}_{\mathrm{eq}}[m]|^2\right\}
= N_0+\sigma_{\mathrm{pil}}[m]+\sigma_{\mathrm{data}}[m],
\label{eq:sigma_w_def}
\end{equation}
where \(\sigma_{\mathrm{pil}}[m]\) and \(\sigma_{\mathrm{data}}[m]\) denote
the residual-pilot variance and the data-induced self-interference variance,
respectively. In the adopted second-order approximation, the dominant
variance contributions are retained, while cross-covariance terms are not
explicitly modeled.

Using the pilot-power vector \(\mathbf{p}\) in~\eqref{eq:pilot_power_vec},
let \(\widehat{\mathbf{H}}_{\mathrm p}\) denote the submatrix of
\(\widehat{\mathbf{H}}_{\mathrm{eff}}\) formed by collecting its columns
indexed by \(\mathcal{Q}_{\mathrm{pilot}}\). Under the local error model
in~\eqref{E_NMSE}, the retained residual-pilot variance contribution is
given by
\begin{equation}
\sigma_{\mathrm{pil}}[m]
=\mathrm{NMSE}
\sum_{t=0}^{L-1}
\big|[\widehat{\mathbf{H}}_{\mathrm{eff}}]_{m,q_t}\big|^2
|x[q_t]|^2,
\end{equation}
or, equivalently, in vector form as
\begin{equation}
\boldsymbol{\sigma}_{\mathrm{pil}}
=\mathrm{NMSE}\,\big(|\widehat{\mathbf{H}}_{\mathrm{p}}|^{\circ 2}\mathbf{p}\big),
\label{eq:sigma_pil_vec}
\end{equation}
where \(|\widehat{\mathbf{H}}_{\mathrm{p}}|^{\circ 2}\) denotes the entry-wise
squared magnitude of \(\widehat{\mathbf{H}}_{\mathrm{p}}\). Assuming
independent zero-mean data symbols with unit average energy, the data-induced self-interference variance is given by
\begin{equation}
\begin{aligned}
\sigma_{\mathrm{data}}[m]
&=\mathrm{NMSE}
\sum_{q\in\mathcal{Q}_{\mathrm{data}}}
\big|[\widehat{\mathbf{H}}_{\mathrm{eff}}]_{m,q}\big|^2 \\
&=\mathrm{NMSE}\Bigg(
\sum_{q=0}^{N-1}\big|[\widehat{\mathbf{H}}_{\mathrm{eff}}]_{m,q}\big|^2 \\
&\qquad\qquad-\sum_{q\in\mathcal{Q}_{\mathrm{pilot}}}
\big|[\widehat{\mathbf{H}}_{\mathrm{eff}}]_{m,q}\big|^2
\Bigg).
\end{aligned}
\label{eq:sigma_data}
\end{equation}

Using the definition of \(\tilde{\mathbf{w}}_{\mathrm{eq}}\) in~\eqref{eq:weq_def}, the pilot-cancelled model in~\eqref{eq:yred_expanded} can be rewritten as
\begin{equation}
\mathbf{y}_{\mathrm{red}}
=\widehat{\mathbf{H}}_{\mathrm{eff}}\mathbf{x}_{\mathrm{d}}
+\tilde{\mathbf{w}}_{\mathrm{eq}}.
\label{eq:yred_equiv}
\end{equation}
The variance expressions above specify the diagonal entries of the
covariance matrix of the equivalent noise-plus-interference term. Let
\begin{equation}
\mathbf{R}_{\mathrm{eq}}
\triangleq
\mathbb{E}\!\left\{
\tilde{\mathbf{w}}_{\mathrm{eq}}
\tilde{\mathbf{w}}_{\mathrm{eq}}^{\mathrm{H}}
\right\}.
\end{equation}
Under the adopted second-order approximation,
\([\mathbf{R}_{\mathrm{eq}}]_{m,m}\approx\sigma_w[m]\). We therefore retain
the diagonal variance matrix as
\begin{equation}
\begin{aligned}
\mathbf{D}
&\triangleq
\mathrm{diag}\!\left(
[\mathbf{R}_{\mathrm{eq}}]_{0,0},
\ldots,
[\mathbf{R}_{\mathrm{eq}}]_{N-1,N-1}
\right) \\
&\approx
\mathrm{diag}\!\big(\sigma_w[0],\ldots,\sigma_w[N-1]\big).
\end{aligned}
\label{eq:w_eq}
\end{equation}
The diagonal matrix \(\mathbf{D}\) retains the position-dependent
disturbance variances required for reliability ordering. Since the
off-diagonal correlations in \(\mathbf{R}_{\mathrm{eq}}\) depend jointly
on the channel realization and the particular estimator, incorporating
them would require estimator-specific covariance information. The adopted
model therefore leaves these terms unparameterized, yielding a tractable
metric that is not tied to a specific estimator. Consequently, scaling by
\(\mathbf{D}^{-1/2}\) performs component-wise variance normalization rather
than exact whitening. The effect of this modeling choice is quantified in
Section~\ref{5}.

\subsection{Symbol-Level INR Metric for Quantifying Residual Pilot Interference}
\label{3B}

This subsection constructs a symbol-level INR metric to identify data-symbol
positions whose post-detection reliability is most severely impaired by residual
pilot interference. After pilot cancellation, the equivalent disturbance in
\eqref{eq:yred_equiv} has position-dependent variance. Without variance
normalization, the LMMSE output reliability would jointly reflect channel
coupling and unequal observation-domain disturbance powers. We therefore
first normalize the observation-domain disturbance using the diagonal
variance matrix \(\mathbf{D}\) in~\eqref{eq:w_eq}, and then evaluate how the
pilot-induced component is propagated to each LMMSE output.

The normalized observation and effective channel are
\begin{equation}
\tilde{\mathbf{y}}\triangleq \mathbf{D}^{-1/2}\mathbf{y}_{\mathrm{red}},
\qquad
\tilde{\mathbf{H}}\triangleq
\mathbf{D}^{-1/2}\widehat{\mathbf{H}}_{\mathrm{eff}}.
\end{equation}
Using these definitions, \eqref{eq:yred_equiv} becomes
\begin{equation}
\tilde{\mathbf{y}}
=
\tilde{\mathbf{H}}\mathbf{x}_{\mathrm d}
+
\bar{\mathbf{w}},
\label{eq:prewhitened_model}
\end{equation}
where \(\bar{\mathbf{w}}=\mathbf{D}^{-1/2}\tilde{\mathbf{w}}_{\mathrm{eq}}\)
has approximately unit per-component variance under the retained
diagonal-variance model.

Let
\(\mathbf{\Lambda}_x=\mathrm{diag}(E_x[0],\ldots,E_x[N-1])\) denote the
symbol-energy prior of \(\mathbf{x}_{\mathrm d}\), with \(E_x[k]=0\) for
\(k\in\mathcal{Q}_{\mathrm{pilot}}\) and \(E_x[k]\) equal to the average
data-symbol energy for \(k\in\mathcal{Q}_{\mathrm{data}}\) in the GI-free
frame. Define
\begin{equation}
\mathbf{C}\triangleq
\tilde{\mathbf{H}}\mathbf{\Lambda}_x\tilde{\mathbf{H}}^{\mathrm{H}}
+\mathbf{I}.
\end{equation}
The LMMSE filter and the corresponding linear estimate are given by
\begin{equation}
\mathbf{G}
=
\mathbf{\Lambda}_x\tilde{\mathbf{H}}^{\mathrm{H}}\mathbf{C}^{-1},
\qquad
\widehat{\mathbf{x}}=\mathbf{G}\tilde{\mathbf{y}}.
\label{eq:lmmse_filter}
\end{equation}
Substituting~\eqref{eq:prewhitened_model} into~\eqref{eq:lmmse_filter}
yields
\begin{equation}
\widehat{\mathbf{x}}
=
\mathbf{G}\tilde{\mathbf{H}}\mathbf{x}_{\mathrm d}
+
\mathbf{G}\bar{\mathbf{w}}.
\end{equation}
For a detected data-symbol position \(m\in\mathcal{Q}_{\mathrm{data}}\), the
\(m\)th equalized output is given by
\begin{equation}
\widehat{x}[m]
=
\sum_{k=0}^{N-1}
[\mathbf{G}\tilde{\mathbf{H}}]_{m,k}x_{\mathrm d}[k]
+
\sum_{n=0}^{N-1}G_{m,n}\bar{w}[n].
\end{equation}
By collecting the coefficient of the desired data symbol \(x_{\mathrm d}[m]\)
and grouping the remaining terms into an equivalent disturbance, this output
can be written as
\begin{equation}
\widehat{x}[m]=a[m]x_{\mathrm d}[m]+e[m],
\qquad m\in\mathcal{Q}_{\mathrm{data}},
\end{equation}
where
\begin{equation}
a[m]\triangleq
[\mathbf{G}\tilde{\mathbf{H}}]_{m,m}
=
\mathbf{g}_m\tilde{\mathbf{h}}_m
=
\sum_{n=0}^{N-1}G_{m,n}\tilde{H}_{n,m},
\end{equation}
where \(\mathbf{g}_m\) denotes the \(m\)th row of
\(\mathbf{G}\) and \(\tilde{\mathbf{h}}_m\) denotes the \(m\)th column of
\(\tilde{\mathbf{H}}\).
The equivalent disturbance term can be expressed as
\begin{equation}
e[m]\triangleq
\sum_{k\neq m}[\mathbf{G}\tilde{\mathbf{H}}]_{m,k}x_{\mathrm d}[k]
+
\sum_{n=0}^{N-1}G_{m,n}\bar{w}[n].
\end{equation}
Here, \(a[m]\) is the effective scalar gain of the desired symbol, whereas
\(e[m]\) contains the residual inter-symbol coupling and the filtered
equivalent disturbance.

Under the adopted diagonal-covariance approximation, the data symbols are
assumed independent and \(\bar{\mathbf{w}}\) is modeled with identity covariance. The output-side disturbance variance is then given by
\begin{equation}
\begin{aligned}
v_{\mathrm{eff}}[m]
&\triangleq \mathbb{E}\!\left\{|e[m]|^2\right\} \\
&=
\sum_{k\neq m}
\big|[\mathbf{G}\tilde{\mathbf{H}}]_{m,k}\big|^2 E_x[k]
+
\sum_{n=0}^{N-1}|G_{m,n}|^2 .
\end{aligned}
\label{eq:veff_def}
\end{equation}
This quantity is the post-equalization disturbance power excluding the
desired scalar component \(a[m]x_{\mathrm d}[m]\). To isolate the
residual-pilot component, \eqref{eq:sigma_w_def} and
\eqref{eq:sigma_pil_vec} yield the pilot-induced fraction of the \(n\)th
normalized observation-domain disturbance as
\begin{equation}
\tilde v_{\mathrm{pil}}[n]\triangleq
\frac{\sigma_{\mathrm{pil}}[n]}{\sigma_w[n]}.
\label{eq:vpil_tilde}
\end{equation}
After LMMSE filtering, its contribution to the \(m\)th equalized output is
weighted by \(|G_{m,n}|^2\). The pilot-induced post-equalization
disturbance power is therefore estimated as
\begin{equation}
J[m]\triangleq
\sum_{n=0}^{N-1}|G_{m,n}|^2\tilde v_{\mathrm{pil}}[n].
\label{eq:J_def}
\end{equation}

Here, \(J[m]\) measures the output-side disturbance contribution attributed
to residual pilot interference under the retained diagonal-variance model,
whereas \(v_{\mathrm{eff}}[m]\) in~\eqref{eq:veff_def} measures the total
post-equalization disturbance power in the scalar model. The symbol-level post-equalization INR is therefore expressed as
\begin{equation}
\mathrm{INR}[m]\triangleq
\frac{J[m]}{v_{\mathrm{eff}}[m]},
\qquad m\in\mathcal{Q}_{\mathrm{data}}.
\label{INR}
\end{equation}
A higher \(\mathrm{INR}[m]\) indicates a larger modeled
residual-pilot contribution relative to the total
post-equalization disturbance. The metric therefore provides
an interference-aware priority measure for data-symbol positions
affected by residual interference from high-power pilots. For Gray-labeled quadrature phase-shift keying (QPSK), the two coded bits
in each data symbol share the same symbol-level INR priority and retain their fixed mapper-input order.
No intra-symbol reliability sorting is applied. The remaining challenge is to protect the
coded bits mapped to the most vulnerable positions without adding GI
resources or receiver iterations, which motivates the LDPC sub-block
interleaving framework developed next.

\begin{figure*}[!t]
    \centering
    \includegraphics[width=0.78\textwidth]{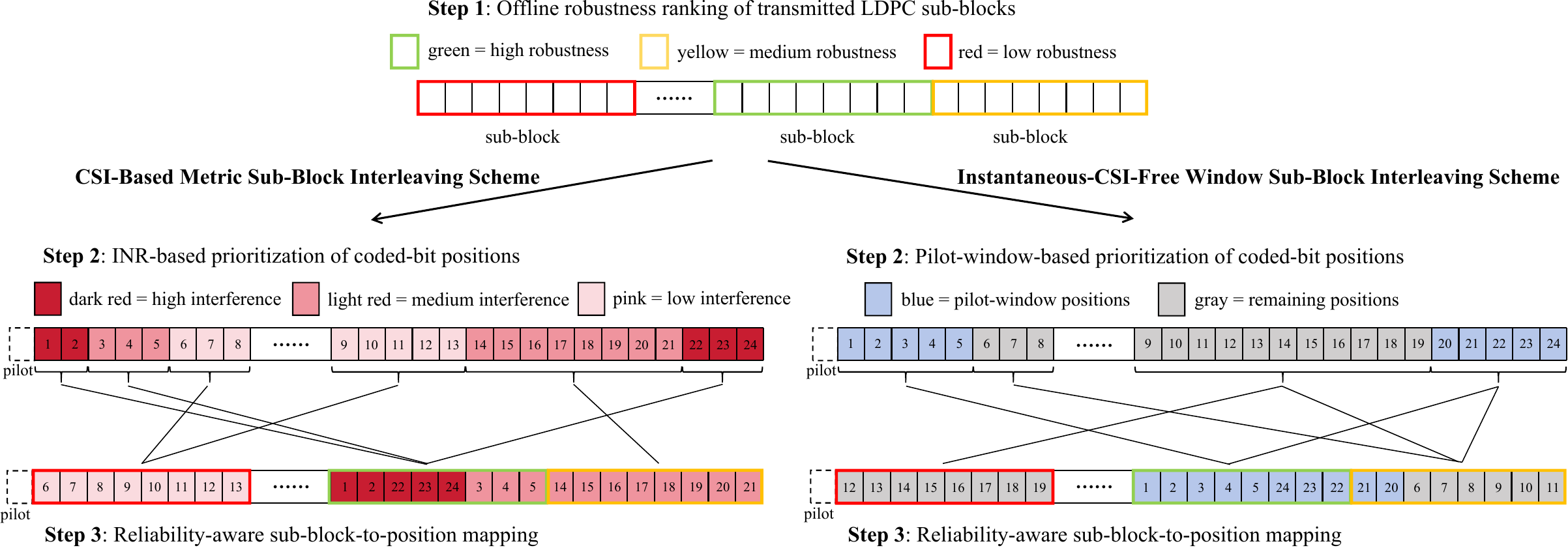}
    \caption{Reliability-aware sub-block interleaving framework. The upper
    part shows the offline robustness ranking of transmitted LDPC sub-blocks,
    while the lower left and lower right branches illustrate the CSI-based
    metric scheme and the instantaneous-CSI-free window scheme, respectively.
    In both schemes, the final permutation maps bits from more robust sub-blocks
    to positions with stronger pilot-induced reliability degradation.}
    \label{fig:sb_interleaving_examples}
\end{figure*}

\section{LDPC Sub-Block Sensitivity Analysis and Proposed Sub-Block Interleaving Framework}
\label{4}

This section develops the coding-layer framework for mitigating the
non-uniform reliability caused by residual pilot interference. As illustrated
in Fig.~\ref{fig:sb_interleaving_examples}, the framework consists of three
steps: offline robustness ranking of transmitted LDPC sub-blocks,
prioritization of vulnerable data-symbol positions and their associated
coded-bit positions, and reliability-aware sub-block-to-position mapping. The
left branch uses the INR metric in~\eqref{INR} to perform
channel-dependent prioritization, whereas the right branch uses an
instantaneous-CSI-free pilot-window rule determined by the pilot locations
and the effective spreading width. In both branches, an invertible interleaving map assigns
bits from more robust sub-blocks to positions with stronger pilot-induced
reliability degradation, and the receiver restores the original order before
LDPC decoding.

\subsection{P-EXIT-Based Sub-Block Sensitivity Metric and Ranking}
\label{4A}

To connect the residual-pilot-induced reliability degradation with the coding
structure, we evaluate how perturbing the input reliability of each
transmitted sub-block influences the overall iterative decoding convergence. As described in Section~\ref{2C}, each
QC-lifted block column corresponding to a transmitted base-matrix column forms
one \(Z\)-bit coded-bit sub-block, which defines the interleaving granularity
used in this work~\cite{ref24,ref25}. Since BP decoding depends on message
propagation over the Tanner graph, this effect cannot be fully characterized
by the local VN degree alone.

We therefore use P-EXIT analysis on the protograph to quantify this
convergence sensitivity~\cite{ref_pexit}. Let \(\mathcal{N}_{\mathrm v}(j)\) and
\(\mathcal{N}_{\mathrm c}(i)\) denote the neighboring CN and VN sets of VN
\(j\) and CN \(i\), respectively, and define
\(\psi(x)\triangleq [J^{-1}(x)]^2\), where \(J(\cdot)\) is the standard Gaussian-approximation mutual-information (MI) function. Given the sub-block-level
channel mutual-information vector \(\mathbf{I}_{\mathrm{ch}}\), where
\(I_{\mathrm{ch}}[j]\) denotes the \emph{a priori} channel mutual information
of sub-block \(j\), the variable-to-check update on edge \((i,j)\) is given by
\begin{equation}
\begin{aligned}
\eta_{\mathrm v}^{(\ell)}(i,j)
&=\psi\!\left(I_{\mathrm{ch}}[j]\right)
+\!\!\sum_{i'\in\mathcal{N}_{\mathrm v}(j)\setminus\{i\}}
\psi\!\left(I_{\mathrm{C}\to\mathrm{V}}^{(\ell-1)}(i',j)\right),\\
I_{\mathrm{V}\to\mathrm{C}}^{(\ell)}(i,j)
&=J\!\left(\sqrt{\eta_{\mathrm v}^{(\ell)}(i,j)}\right),
\end{aligned}
\label{eq:pexit_vc}
\end{equation}
while the check-to-variable update is given by
\begin{equation}
\begin{aligned}
\eta_{\mathrm c}^{(\ell)}(i,j)
&=\!\!\sum_{j'\in\mathcal{N}_{\mathrm c}(i)\setminus\{j\}}
\psi\!\left(1-I_{\mathrm{V}\to\mathrm{C}}^{(\ell)}(i,j')\right),\\
I_{\mathrm{C}\to\mathrm{V}}^{(\ell)}(i,j)
&=1-J\!\left(\sqrt{\eta_{\mathrm c}^{(\ell)}(i,j)}\right).
\end{aligned}
\label{eq:pexit_cv}
\end{equation}
After \(\ell_{\max}\) iterations, the \emph{a posteriori} probability (APP) mutual information of sub-block \(k\), denoted by \(I_{\mathrm{APP}}[k]\), is obtained by combining its \emph{a priori} channel mutual information and all incoming check-node messages. Sub-blocks excluded by puncturing or rate matching are assigned zero
channel mutual information, and only the transmitted set
\(\mathcal{V}_{\mathrm{tx}}\) is ranked for interleaving.

The sensitivity is evaluated around a common baseline operating point near
the decoding threshold, where the P-EXIT recursion remains in the transition
region rather than being trapped in a nonconvergent regime or saturated near
unity. We therefore assign a common mutual information \(I_0\) to
all transmitted sub-blocks and determine it from
\begin{equation}
f(I_0)\triangleq
\min_{k\in\mathcal{V}_{\mathrm{tx}}} I_{\mathrm{APP}}[k]-I_{\mathrm{tar}},
\end{equation}
where \(f(I_0)\) measures the convergence margin of the least reliable
transmitted sub-block relative to \(I_{\mathrm{tar}}\). Since the P-EXIT
output increases with \(I_0\), \(I_0\in[0,1]\) is obtained by bisection until
\(|f(I_0)|\) is below a prescribed tolerance. The target
\(I_{\mathrm{tar}}\) is chosen close to one but below saturation.

At this baseline operating point, the overall convergence quality is measured
by the average \emph{a posteriori} mutual information
\begin{equation}
\bar I_{\mathrm{APP}}(\mathbf{I}_{\mathrm{ch}})
\triangleq
\frac{1}{|\mathcal{V}_{\mathrm{tx}}|}
\sum_{k\in\mathcal{V}_{\mathrm{tx}}} I_{\mathrm{APP}}[k].
\end{equation}
The sensitivity of transmitted sub-block \(k\) is then defined as
\begin{equation}
S[k]\triangleq
\frac{\partial \bar I_{\mathrm{APP}}(\mathbf{I}_{\mathrm{ch}})}
{\partial I_{\mathrm{ch}}[k]},
\quad k\in\mathcal{V}_{\mathrm{tx}}.
\end{equation}
This quantity measures how strongly the convergence quality changes with
the channel reliability of sub-block \(k\).

For offline ranking, \(S[k]\) is evaluated by a central finite difference.
Let \(\Delta I>0\) be a small perturbation step and \(\mathbf{e}_k\) be the
\(k\)th standard basis vector. The sensitivity is approximated as
\begin{equation}
S[k]\approx
\frac{
\bar I_{\mathrm{APP}}(\mathbf{I}_{\mathrm{ch}}+\Delta I\mathbf{e}_k)
-\bar I_{\mathrm{APP}}(\mathbf{I}_{\mathrm{ch}}-\Delta I\mathbf{e}_k)}
{2\Delta I}.
\label{S[k]}
\end{equation}
A larger \(S[k]\) implies that even a modest perturbation in the channel
reliability of sub-block \(k\) induces a proportionally larger shift in the
average APP mutual information. Hence, degrading this sub-block’s reliability is more
detrimental to the decoding trajectory, making it less suitable for strongly
interfered positions. Conversely, a smaller \(S[k]\) indicates higher
robustness against such degradation.

The transmitted sub-blocks are sorted in ascending order of \(S[k]\),
yielding
\(\mathcal{R}=(\mathcal{R}_r)_{r=1}^{|\mathcal{V}_{\mathrm{tx}}|}\), where
\(\mathcal{R}_1\) is the least sensitive, and hence most robust, sub-block.
For rate-matched codes, \(\mathcal{V}_{\mathrm{tx}}\) is determined by the
rate-matching pattern. The ranking is generated offline for each active code
configuration, defined by the base graph, lifting factor, code rate, and
redundancy version, using a prescribed set of P-EXIT parameters. It is then
reused across channel realizations and pilot configurations. Since the
ranking is constructed in the MI domain, neither the operating signal-to-noise ratio (SNR) nor the
modulation constellation enters explicitly. Section~\ref{5} evaluates the
resulting rankings against finite-length decoder sensitivities under
different code and decoder configurations. The ranking corresponds to Step~1 in
Fig.~\ref{fig:sb_interleaving_examples} and provides the source-sub-block
order used by both interleaving branches.

\begin{algorithm}[t]
\caption{Offline P-EXIT-Based Robustness Ranking}
\label{alg:pexit_rank}
\begin{algorithmic}[1]
\Require Protograph \(\mathbf{B}\), active rate-matching pattern,
parameters \(\ell_{\max}\), \(I_{\mathrm{tar}}\), \(\Delta I\), and
tolerance \(\epsilon_I\)
\Ensure Sensitivity values \(\{S[k]\}_{k\in\mathcal{V}_{\mathrm{tx}}}\) and
robustness ranking \(\mathcal{R}\)

\State Set \(I_{\mathrm{ch}}[k]\gets 0\) for each punctured or unselected
mother-code sub-block
\State Find \(I_0\in[0,1]\) by bisection such that
\(|f(I_0)|\le\epsilon_I\)
\State Set \(I_{\mathrm{ch}}[k]\gets I_0\) for all
\(k\in\mathcal{V}_{\mathrm{tx}}\)

\ForAll{\(k\in\mathcal{V}_{\mathrm{tx}}\)}
    \State \(\mathbf{I}_{\mathrm{ch}}^{(+)}\gets \mathbf{I}_{\mathrm{ch}}\),
    \(I_{\mathrm{ch}}^{(+)}[k]\gets I_{\mathrm{ch}}[k]+\Delta I\)
    \State Run P-EXIT with \(\mathbf{I}_{\mathrm{ch}}^{(+)}\) for
    \(\ell_{\max}\) iterations and compute \(\bar I_{\mathrm{APP}}^{(+)}\)

    \State \(\mathbf{I}_{\mathrm{ch}}^{(-)}\gets \mathbf{I}_{\mathrm{ch}}\),
    \(I_{\mathrm{ch}}^{(-)}[k]\gets I_{\mathrm{ch}}[k]-\Delta I\)
    \State Run P-EXIT with \(\mathbf{I}_{\mathrm{ch}}^{(-)}\) for
    \(\ell_{\max}\) iterations and compute \(\bar I_{\mathrm{APP}}^{(-)}\)

    \State \(S[k]\gets
    \big(\bar I_{\mathrm{APP}}^{(+)}-\bar I_{\mathrm{APP}}^{(-)}\big)/(2\Delta I)\)
\EndFor

\State \(\mathcal{R}\gets
\operatorname*{argsort}_{k\in\mathcal{V}_{\mathrm{tx}}}
\bigl(S[k],k\bigr)\)
\end{algorithmic}
\end{algorithm}

\subsection{CSI-Based Metric Sub-Block Interleaving Scheme}
\label{4B}

Residual pilot interference makes the detected data-symbol reliability
strongly position-dependent. As shown by the left branch of
Fig.~\ref{fig:sb_interleaving_examples}, the CSI-based metric scheme uses
the INR metric in~\eqref{INR} to prioritize vulnerable data-symbol positions
and their associated coded-bit positions, and then matches this reliability
pattern with the sub-block robustness ranking in Section~\ref{4A}. The
resulting invertible bit permutation maps coded bits from more robust
sub-blocks to positions with stronger pilot-induced reliability degradation,
without introducing GI overhead. The scheme is intended for feedback
scenarios in which the channel remains approximately invariant over channel
estimation, feedback, and interleaver update.

Within a coherence interval, the receiver feeds back a quantized
representation of the sparse path CSI used to construct
\(\widehat{\mathbf{H}}_{\mathrm{eff}}\), rather than the
prioritized-position list. Both terminals reconstruct the same quantized
channel and apply the same variance-normalized processing to obtain an
identical INR-based permutation. The new permutation is activated at a
predefined boundary of a subsequent block, with the previous permutation
retained until activation. A predefined window-based permutation or the
identity mapping is used during initialization. Channel estimation,
feedback, permutation activation, and subsequent transmission are assumed
to occur within the same coherence interval.
In high-mobility scenarios, CSI needs to be updated more frequently
within the channel coherence time. This may increase the feedback
signaling overhead per unit time required by the CSI-based interleaver.
However, the window scheme in Section~\ref{4C} avoids this dependence
on timely CSI feedback, as it requires only the shared pilot
configuration and the spreading width \(Q\), which is determined by
the delay--Doppler range and the fractional-Doppler spreading margin.
The same window priorities thus remain applicable as long as the
channel stays within this range. For the CSI-based scheme, a large
feedback delay may cause the INR-based position ranking to deviate
from the actual interference pattern, which may partially reduce
the interleaving gain. Since the ranking relies only on the relative
order of the position INRs, moderate CSI aging is expected to have
a limited impact. A detailed investigation under outdated CSI will be considered as future work.

Position ranking is restricted to the data-symbol index set \(\mathcal{Q}_{\mathrm{data}}\). For a
prescribed number \(K\) of prioritized data symbols, the indices with the
largest \(\mathrm{INR}[m]\) values form \(\mathcal{H}\) in descending INR
order. Since pilot insertion makes the
physical data-symbol indices nonconsecutive, each \(m\in\mathcal{H}\) is
represented by its rank \(\eta(m)\) in the ascending list of
\(\mathcal{Q}_{\mathrm{data}}\). Let \(\mathcal{A}\) be the modulation
alphabet and \(B_{\mathrm{s}}\triangleq\log_2|\mathcal{A}|\) the number of
coded bits per data symbol. The corresponding high-priority coded-bit
positions \(\mathcal{I}_{\mathrm{high}}\) are generated by
\begin{equation}
\beta=\bigl(\eta(m)-1\bigr)B_{\mathrm{s}}+\mu,\qquad
\mu\in\{1,\ldots,B_{\mathrm{s}}\}.
\end{equation}
Here, \(\mu\) indexes the mapper-input bits within each data symbol
in their fixed order.

Let
\(\mathbf{c}_{\mathrm{tx}}\in\{0,1\}^{N_{\mathrm{bit}}}\) denote the
transmitted coded-bit sequence after puncturing or rate matching, where
\(N_{\mathrm{bit}}=N_{\mathrm d}B_{\mathrm{s}}\). It is partitioned into
consecutive \(Z\)-bit sub-blocks according to
\(\mathcal{V}_{\mathrm{tx}}\). Concatenating their source indices in
ascending order of \(S[k]\), while preserving the intra-sub-block order,
yields a source list \(\mathcal{S}\) from the most to the least robust
sub-blocks.

We define \(\rho\) as a target-to-source permutation, where \(\rho(b)\) is
the source index placed at target position \(b\). The first
\(|\mathcal{I}_{\mathrm{high}}|\) entries of \(\mathcal{S}\) are mapped
one-to-one to \(\mathcal{I}_{\mathrm{high}}\). The unused source indices are
then assigned in ascending order to the remaining target positions. The
interleaved coded-bit sequence is
\begin{equation}
c_{\mathrm{tx},\rho}[b]=c_{\mathrm{tx}}[\rho(b)],\qquad
b\in\{1,\ldots,N_{\mathrm{bit}}\}.
\end{equation}
Since \(\rho\) is a permutation, the mapping is inherently invertible. At
the receiver, the inverse permutation associated with the active
update identifier restores the LLR order required by the
LDPC decoder. A new position ranking and permutation are generated when the
channel changes appreciably.

This construction provides coding-layer reliability matching by placing
more robust sub-blocks at positions with stronger pilot-induced degradation
and more sensitive sub-blocks at less vulnerable positions.

\subsection{Instantaneous-CSI-Free Window Sub-Block Interleaving Scheme}
\label{4C}

The CSI-based metric scheme requires channel feedback and online INR
evaluation. When either is impractical, an instantaneous-CSI-free
alternative is desirable. As shown by the right branch of
Fig.~\ref{fig:sb_interleaving_examples}, the instantaneous-CSI-free window
scheme uses the pilot locations and the configured effective spreading
width \(Q\) to identify data-symbol positions likely to be affected by
residual pilot spreading.

The scheme uses the effective spreading width \(Q\) in Section~\ref{2B} only
as a structural window radius. Since the dominant residual pilot energy is
typically concentrated within a local neighborhood of each pilot, we define
a circular window around every pilot location
\(q_t\in\mathcal{Q}_{\mathrm{pilot}}\) as
\begin{equation}
\mathcal{W}(q_t)\triangleq
\left\{(q_t+\delta)\bmod N:\delta=-Q,\ldots,Q\right\}.
\end{equation}
The window-prioritized symbol set is then constructed as
\begin{equation}
\mathcal{H}_{\mathrm{win}}\triangleq
\left(\bigcup_{q_t\in\mathcal{Q}_{\mathrm{pilot}}}\mathcal{W}(q_t)\right)
\cap\mathcal{Q}_{\mathrm{data}}.
\end{equation}
Overlapping windows are counted once, and positions are prioritized by
their minimum circular distance to the pilot set. Because
\(\mathcal{Q}_{\mathrm{pilot}}\) and \(Q\) are common system parameters,
both terminals construct the same \(\mathcal{H}_{\mathrm{win}}\) without
instantaneous CSI or feedback.

The window scheme orders \(\mathcal{H}_{\mathrm{win}}\) by circular
distance to the nearest pilot, with smaller distances assigned higher
priority. The resulting sequence is converted to coded-bit positions using
the same rank mapping \(\eta(m)\) and \(B_{\mathrm{s}}\)-bit expansion as
in Section~\ref{4B}, after which the same invertible permutation and
receiver inverse mapping are applied.

The resulting permutation can be precomputed but is less adaptive than that
of the CSI-based metric scheme because its priorities reflect a structural
pilot-spreading prior rather than the instantaneous INR distribution.
Algorithm~\ref{alg:sb_interleaver} summarizes the unified
permutation-construction procedure for the two branches in
Fig.~\ref{fig:sb_interleaving_examples}.

\begin{algorithm}[!t]
\caption{Unified Sub-Block Interleaver Construction}
\label{alg:sb_interleaver}
\begin{algorithmic}[1]
\Require Data set \(\mathcal{Q}_{\mathrm{data}}\), pilot set
\(\mathcal{Q}_{\mathrm{pilot}}\), bits per data symbol \(B_{\mathrm{s}}\),
sub-block size \(Z\), robustness ranking \(\mathcal{R}\), and mode
\(\in\{\textsf{Metric},\textsf{Window}\}\). The mode-specific inputs are
CSI and \(K\) for \(\textsf{Metric}\) mode or configured radius \(Q\) for
\(\textsf{Window}\) mode
\Ensure Permutation \(\rho\) and inverse permutation \(\rho^{-1}\) over
\(N_{\mathrm{bit}}=|\mathcal{Q}_{\mathrm{data}}|B_{\mathrm{s}}
=N_{\mathrm d}B_{\mathrm{s}}\) transmitted coded bits

\If{mode is \(\textsf{Metric}\)}
    \State Compute \(\mathrm{INR}[m]\) for \(m\in\mathcal{Q}_{\mathrm{data}}\)
    \State Set \(\mathcal{H}\) to the \(K\) data-symbol indices with the largest
    \(\mathrm{INR}[m]\), sorted in descending INR order 
\Else
    \State Set
    \(\mathcal{H}\gets
    \left(\bigcup_{q_t\in\mathcal{Q}_{\mathrm{pilot}}}\mathcal{W}(q_t)\right)
    \cap\mathcal{Q}_{\mathrm{data}}\)
    \State Sort \(\mathcal{H}\) by increasing circular distance to the nearest pilot
\EndIf

\State Compute the rank mapping \(\eta(m)\) over
\(\mathcal{Q}_{\mathrm{data}}\)
\State Generate \(\mathcal{I}_{\mathrm{high}}\) from \(\mathcal{H}\) by
\(\beta=(\eta(m)-1)B_{\mathrm{s}}+\mu,\ \mu=1,\ldots,B_{\mathrm{s}}\)
\State Build the source-index list \(\mathcal{S}\) by concatenating the
source indices of transmitted \(Z\)-bit sub-blocks according to
\(\mathcal{R}\), while preserving the intra-sub-block order

\State \(n_{\mathrm h}\gets|\mathcal{I}_{\mathrm{high}}|\)
\State Set \(\rho(\mathcal{I}_{\mathrm{high}}[i])\gets\mathcal{S}[i]\), \(i=1,\ldots,n_{\mathrm h}\)
\State Let \(\mathcal{T}\) be the remaining target indices in ascending order
\State Let \(\mathcal{U}\) be the unused source indices in ascending order
\State Set \(\rho(\mathcal{T}[i])\gets\mathcal{U}[i]\), \(i=1,\ldots,|\mathcal{T}|\)
\State Compute \(\rho^{-1}\) from \(\rho\)
\end{algorithmic}
\end{algorithm}

\subsection{Complexity and Feedback Overhead}
\label{4D}

We evaluate the online incremental complexity and signaling overhead of the
proposed framework compared with the baseline AFDM soft-detection and standard
LDPC decoding chain without interleaving. The sub-block robustness ranking
in Section~\ref{4A} is obtained offline by repeated P-EXIT recursions with
finite-difference perturbations. Once the code and P-EXIT parameters are
fixed, this ranking is reused across channel realizations and is excluded
from the online cost.

Let \(N_{\mathrm{bit}}=N_{\mathrm d}B_{\mathrm{s}}\). The bit interleaver
and inverse LLR deinterleaver require only linear reordering, with
complexity \(O(N_{\mathrm{bit}})\). For receiver-side metric evaluation,
the matrix factorization or inversion required by the variance-normalized
LMMSE detector in~\eqref{eq:lmmse_filter} is already part of soft
detection. Given the resulting filter quantities, the additional
metric-related cost is
\begin{equation}
C_{\mathrm{metric}}
=
O(NN_{\mathrm d})
+
O(N_{\mathrm d}\log N_{\mathrm d})
+
O(N_{\mathrm{bit}}),
\end{equation}
where the three terms correspond to INR evaluation, prioritized-position
sorting, and bit/LLR permutation, respectively. Since
\(N_{\mathrm d}=N-L\approx N\), the computational complexity of the
INR-evaluation term is approximated as \(O(N^2)\).
When the transmitter reconstructs the permutation from feedback,
it performs the same filter update once per CSI report. The resulting filter
and INR quantities are reused by all data blocks sharing that report.

Each CSI update contains quantized path delays, Doppler shifts, gain
magnitudes, and phases, as well as a channel-norm field, an update
identifier, and a cyclic redundancy check (CRC). An update is reusable across multiple subsequent
blocks within the coherence interval. Section~\ref{5} evaluates the
feedback overhead and normalized effective throughput for a representative
quantization and update configuration. The instantaneous-CSI-free window
scheme requires only \(O(N_{\mathrm{bit}})\) online bit/LLR reordering.
Neither scheme requires additional pilots or guard resources, although the
CSI-based metric scheme incurs feedback signaling overhead.

\section{Simulation Results and Discussion}
\label{5}

\begin{table*}[!t]
    \color{black}
    \centering
    \caption{Comparison of BLER performance with different disturbance covariance models.}
    \label{tab:covariance_comparison}
    \footnotesize
    \setlength{\tabcolsep}{3.5pt}
    \renewcommand{\arraystretch}{1.08}
    \begin{tabular*}{\textwidth}{@{\extracolsep{\fill}}lccccc@{}}
        \toprule
        Configuration
        & Off-diagonal ratio & SNR (dB)
        & \begin{tabular}[c]{@{}c@{}}Oracle full\\covariance\end{tabular}
        & \begin{tabular}[c]{@{}c@{}}Oracle diagonal\\covariance\end{tabular}
        & \begin{tabular}[c]{@{}c@{}}Modeled diagonal\\covariance (proposed)\end{tabular} \\
        \midrule
        C1
        & 0.9020 & 5 & \textbf{0.09783} & 0.1391 & 0.1549 \\
        & & 7 & \textbf{0.04022} & 0.05489 & 0.05978 \\
        \addlinespace[2pt]
        C2
        & 0.8732 & 5 & \textbf{0.1489} & 0.1761 & 0.1918 \\
        & & 7 & \textbf{0.04457} & 0.05435 & 0.06087 \\
        \addlinespace[2pt]
        C3
        & 0.8536 & 5 & \textbf{0.1092} & 0.1332 & 0.1440 \\
        & & 7 & \textbf{0.03641} & 0.04402 & 0.04837 \\
        \bottomrule
    \end{tabular*}

    \vspace{2pt}
    \parbox{0.98\textwidth}{\scriptsize All models use the same non-interleaved transmissions with \(Z=12\), 
    \(N_{\mathrm d}=396\), and an effective-channel NMSE of approximately \(-8\) dB. C1 uses \(|a_i|\leq0.5\), an aggregate pilot-to-data-symbol energy ratio of \(30\) dB, \(P=4\), \(l_{\max}=6\), and \(k_{\max}=3\). C2 differs from C1 only in \(|a_i|\leq0.1\), while C3 differs from C1 only in the pilot-to-data-symbol energy ratio of \(25\) dB. For the oracle covariance \(\mathbf R_{\mathrm{eq}}^{\mathrm{or}}\), the off-diagonal ratio evaluated at an SNR of \(6\) dB is \(\sum_{m\ne n}|[\mathbf R_{\mathrm{eq}}^{\mathrm{or}}]_{m,n}|^2/ \|\mathbf R_{\mathrm{eq}}^{\mathrm{or}}\|_{\mathrm F}^2\).}
\end{table*}

This section examines the disturbance-covariance approximation
and the two reliability rankings, and then evaluates BLER and
normalized effective throughput. Unless otherwise specified, simulations employ 5G NR
QC-LDPC BG1 with the \(46\times68\) base matrix, code rate \(R=1/3\),
redundancy version \(\mathrm{RV}=0\), Gray-labeled QPSK, and BP decoding
with at most \(20\) iterations. For QPSK, the first and second mapper-input
bits set the quadrature and in-phase signs, respectively, with 0 and 1
corresponding to positive and negative components. The first two VN groups are punctured,
leaving \(66\) transmitted sub-blocks~\cite{ref24}. The AFDM parameters are
\(f_{\mathrm c}=3~\mathrm{GHz}\), \(\Delta f=15~\mathrm{kHz}\),
\(k_\nu=4\), \(c_1=(2(k_{\max}+k_\nu)+1)/(2N)\), and \(c_2=\pi\). The default channel contains \(P=4\) paths with
\(l_{\max}=6\), \(k_{\max}=3\), \(a_i\in(-1/2,1/2]\), and
\(h_i\sim\mathcal{CN}(0,1/P)\)~\cite{ref2}. The average data-symbol
energy is normalized to unity, so the reported SNR is \(1/N_0\).

Unless otherwise specified, three equal-power pilots are used with an
aggregate pilot-to-data-symbol energy ratio of \(30\) dB.
For position ranking, the CSI-based and oracle-position schemes use
\(K=N_{\mathrm d}\). The GI-based benchmark adopts \(Q=104\) and
the enlarged-frame construction in Section~\ref{2B}. The receiver applies
one-shot pilot cancellation followed by component-wise variance-normalized
LMMSE detection. For the simulations at the reported NMSE levels, imperfect
CSI is generated by perturbing the sparse channel parameters before
constructing \(\widehat{\mathbf{H}}_{\mathrm{eff}}\). Random perturbations
are applied to the complex path gains and normalized Doppler shifts, while
the discrete path delays are assumed to be correctly estimated. The
perturbation levels are selected such that the measured effective-channel
NMSE is approximately \(-8\) or \(-10\) dB. In
Fig.~\ref{fig:practical_estimator_bler}, estimator-generated errors are used
directly without NMSE rescaling. Configuration-specific changes are stated
with the corresponding results.

\subsection{Validation of the Disturbance Model and Symbol-Level INR Metric}
\label{subsec:disturbance_inr_validation}

The effect of the disturbance-covariance approximation is evaluated under
configurations C1--C3 in Table~\ref{tab:covariance_comparison}.
The diagonal entries of \(\mathbf{R}_{\mathrm{eq}}\) denote the
noise-plus-interference powers at individual DAFT-domain observations,
while its off-diagonal entries capture correlations induced by shared
channel-estimation errors. We compare the BLER of the proposed receiver
with those of the oracle-diagonal and oracle full-covariance receivers.
Specifically, the proposed receiver uses \(\mathbf{D}\) in
\eqref{eq:w_eq}, the oracle-diagonal receiver employs the exact diagonal
of \(\mathbf{R}_{\mathrm{eq}}\), and the oracle full-covariance receiver
uses the complete matrix. Compared with the oracle-diagonal receiver, the proposed
receiver incurs a modest BLER increase. This indicates that
the modeled diagonal variances retain much of the performance
obtained with exact diagonal variances. Both receivers neglect
off-diagonal correlations, whereas the oracle full-covariance
receiver exploits these correlations and achieves the lowest
BLER. Its advantage over the oracle-diagonal receiver decreases
in C2 and C3.

\begin{figure}[!t]
    \centering
    \subfloat[\color{black}\(\mathrm{NMSE}=-8\) dB.]{
        \includegraphics[
            width=0.62\linewidth,
            pagebox=cropbox
        ]{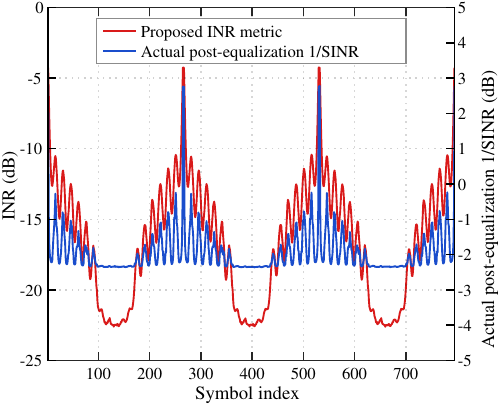}
        \label{fig:inr_nmse8}
    }\\[0.5em]
    \subfloat[\color{black}\(\mathrm{NMSE}=-10\) dB.]{
        \includegraphics[
            width=0.62\linewidth,
            pagebox=cropbox
        ]{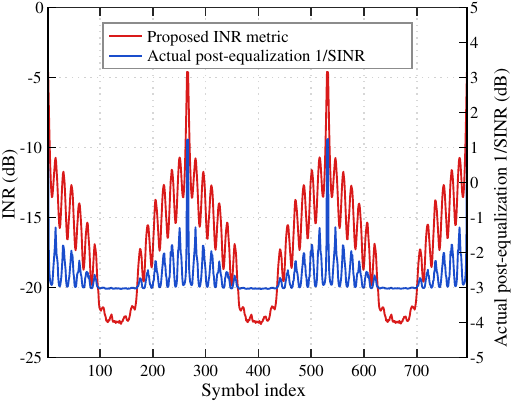}
        \label{fig:inr_nmse10}
    }
    \caption{Channel-averaged profiles of the proposed INR metric and actual
    post-equalization inverse SINR versus data-symbol position for
    \(N_{\mathrm d}=792\) at an SNR of \(8\) dB. Each profile is averaged over 1000 independent channel realizations.}
    \label{fig:inr_compare}
\end{figure}

Fig.~\ref{fig:inr_compare} compares the channel-averaged profiles of
the proposed INR and the inverse of the actual post-equalization
signal-to-interference-plus-noise ratio (SINR). Their
channel-averaged profiles exhibit dominant peaks and low-interference
regions at largely the same symbol positions. As shown in
Figs.~\ref{fig:inr_compare}(a) and~\ref{fig:inr_compare}(b), reducing the
NMSE from \(-8\) to \(-10\) dB attenuates the residual pilot interference
and lowers both profiles while preserving their localized spatial
structure. These averaged profiles indicate that the INR metric captures
the main high-interference regions.

Table~\ref{tab:inr_rank_agreement} further compares the INR-based and
actual post-equalization inverse-SINR rankings using the Spearman rank
correlation and Top-\(10\%\) overlap. The positive mean Spearman correlations indicate that higher-INR
positions tend to exhibit lower actual post-equalization SINR.
Under both controlled and practical estimation errors, the
top-\(10\%\) overlap is approximately four to six times the
random-ranking baseline. These results support the INR metric for prioritizing
data-symbol positions affected by residual pilot interference.
The resulting BLER gains are evaluated in
Section~\ref{subsec:bler_throughput}.

\begin{table}[!t]
    \color{black}
    \centering
    \caption{Comparison of INR-based and actual post-equalization inverse-SINR rankings.}
    \label{tab:inr_rank_agreement}
    \footnotesize
    \setlength{\tabcolsep}{3.5pt}
    \renewcommand{\arraystretch}{1.10}
    \begin{tabular*}{\columnwidth}{
        @{\extracolsep{\fill}}
        l
        cc
        @{}
    }
        \toprule
        Configuration
        & Spearman
        & Top-\(10\%\) overlap \\
        \midrule
        C1
            & 0.559 & 0.537 \\
        C2
            & 0.615 & 0.606 \\
        C3
            & 0.570 & 0.612 \\
        Practical estimator (Fig.~\ref{fig:practical_estimator_bler}(a))
            & 0.571 & 0.421 \\
        Random ranking
            & 0     & 0.101 \\
        \bottomrule
    \end{tabular*}

    \vspace{1mm}
    \begin{minipage}{\columnwidth}
        \footnotesize
        All entries are per-realization rank statistics averaged at an SNR of
        \(6\) dB. Configurations C1--C3 follow the settings in
        Table~\ref{tab:covariance_comparison}. The practical-estimator entry
        uses the configuration of Fig.~\ref{fig:practical_estimator_bler}(a). The
        random-ranking row gives the chance-level baseline.
    \end{minipage}
\end{table}

\subsection{Validation of P-EXIT-Based Sub-Block Sensitivity}
\label{subsec:pexit_validation}

\begin{figure}[!t]
    \centering
    \includegraphics[
        width=0.63\linewidth,
        pagebox=cropbox
    ]{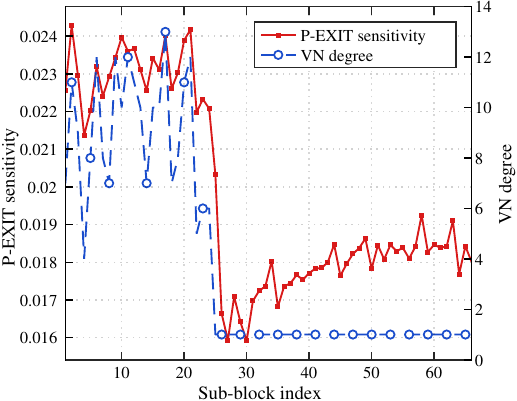}
    \caption{Rate-aware P-EXIT sensitivity and VN degree versus transmitted
    sub-block index, where 5G NR LDPC BG1 with \(R=1/3\), \(Z=12\), and
    \(\mathrm{RV}=0\) is used.}
    \label{fig:sk_bg1}
\end{figure}

For the default code configuration, the P-EXIT parameters are
\(\ell_{\max}=20\), \(I_{\mathrm{tar}}=0.99\),
\(\Delta I=10^{-3}\), and \(\epsilon_I=10^{-4}\).
The resulting sensitivity profile is compared with the VN degree in
Fig.~\ref{fig:sk_bg1}. Lower-degree VNs generally exhibit smaller
sensitivity, but sub-blocks of the same degree can have distinct \(S[k]\)
values because P-EXIT captures the complete protograph connectivity,
puncturing and rate matching, and iterative information propagation.
Thus, VN degree provides only a coarse structural proxy, whereas P-EXIT
yields the fine-grained robustness ordering used by the proposed schemes.

Table~\ref{tab:pexit_validation}(a) validates the P-EXIT sensitivity
ranking using finite-length decoder simulations. The empirical sensitivity is obtained
by individually perturbing the channel MI of each transmitted sub-block,
while keeping the channel MIs of the other sub-blocks fixed, and measuring
the resulting change in the mean decoder-output APP-MI. Unlike the protograph-level
P-EXIT recursion, this measure incorporates the finite lifted graph,
decoder algorithm, and iteration limit. The positive Spearman correlations
across both base graphs, multiple rates and lifting factors, and BP and
normalized min-sum (NMS) decoding show that the P-EXIT ordering remains
informative across the tested code and decoder configurations.

\begin{table}[!t]
    \color{black}
    \centering
    \caption{Validation of rate-aware P-EXIT sub-block sensitivity.}
    \label{tab:pexit_validation}
    \footnotesize
    \setlength{\tabcolsep}{3.5pt}
    \renewcommand{\arraystretch}{1.10}

    \begin{threeparttable}

        \begin{tabular*}{\columnwidth}{
            @{\extracolsep{\fill}}
            ccclc
            @{}
        }
            \multicolumn{5}{c}{
                \textit{(a) P-EXIT prediction versus finite-length
                decoder sensitivity}
            }\\[2pt]

            \toprule
            BG
            & \(Z\)
            & Rate
            & Decoder (iter.)
            & Spearman \\
            \midrule

            1 & 12 & \(1/3\) & BP (20)  & 0.786 \\
            1 & 12 & \(2/3\) & BP (20)  & 0.620 \\
            1 & 24 & \(1/3\) & BP (20)  & 0.862 \\
            2 & 12 & \(1/2\) & BP (20)  & 0.716 \\
            1 & 12 & \(1/3\) & BP (10)  & 0.683 \\
            1 & 12 & \(1/3\) & NMS (20) & 0.570 \\

            \bottomrule
        \end{tabular*}

        \vspace{5pt}

        \begin{tabular*}{\columnwidth}{
            @{\extracolsep{\fill}}
            lcccc
            @{}
        }
            \multicolumn{5}{c}{
                \textit{\shortstack{(b) End-to-end AFDM validation\\
                under residual pilot interference}}
            }\\[2pt]

            \toprule
            \shortstack{Pilot-interference-stressed\\sub-block group}
            & \shortstack{P-EXIT\\sensitivity}
            & BLER
            & BER
            & \shortstack{Mean\\APP-MI} \\
            \midrule

            \textbf{Robust}
            & \textbf{0.01654}
            & \textbf{0.1648}
            & \textbf{0.02676}
            & \textbf{0.90447} \\

            Intermediate
            & 0.01842
            & 0.1666
            & 0.02832
            & 0.90112 \\

            Sensitive
            & 0.02394
            & 0.1852
            & 0.03406
            & 0.88867 \\

            \bottomrule
        \end{tabular*}

        \begin{tablenotes}[flushleft]
            \scriptsize
            \item[]
            Lower P-EXIT sensitivity indicates greater robustness.
            In (b), the three groups are mapped to the same worst
            \(10\%\) INR positions under BG1, \(Z=12\), \(R=1/3\),
            an SNR of \(5\) dB, and an effective NMSE of approximately
            \(-8\) dB.
        \end{tablenotes}

    \end{threeparttable}
\end{table}

The end-to-end relevance of this ordering is further evaluated in
Table~\ref{tab:pexit_validation}(b). When equally sized robust,
intermediate, and sensitive sub-block groups are mapped to the same
\(10\%\) of positions with the largest INR values under paired link
realizations, the BLER and bit error rate (BER) increase from the robust
group to the sensitive group, while the mean APP-MI decreases. In
particular, the robust group achieves an approximately \(11\%\) lower
BLER than the sensitive group. These results indicate that a smaller
\(S[k]\) identifies sub-blocks that better tolerate residual pilot
interference, supporting the use of the offline P-EXIT ranking for
reliability-aware interleaving.

\subsection{BLER and Normalized Effective Throughput}
\label{subsec:bler_throughput}

\begin{figure}[!t]
    \centering
    \subfloat[\color{black}
        \(N_{\mathrm d}=396\), effective-channel
        \(\mathrm{NMSE}=-8\) dB.
    ]{
        \includegraphics[
            width=0.62\linewidth,
            pagebox=cropbox
        ]{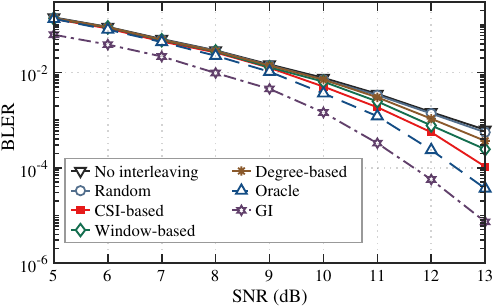}
        \label{fig:bler_n396_nmse8}
    }\\[0.5em]
    \subfloat[\color{black}
        \(N_{\mathrm d}=792\), effective-channel
        \(\mathrm{NMSE}=-8\) dB.
    ]{
        \includegraphics[
            width=0.62\linewidth,
            pagebox=cropbox
        ]{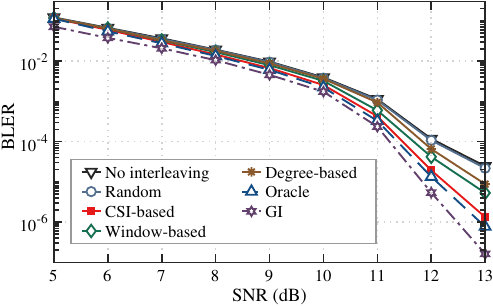}
        \label{fig:bler_n792_nmse8}
    }\\[0.5em]
    \subfloat[\color{black}
        \(N_{\mathrm d}=792\), effective-channel
        \(\mathrm{NMSE}=-10\) dB.
    ]{
        \includegraphics[
            width=0.62\linewidth,
            pagebox=cropbox
        ]{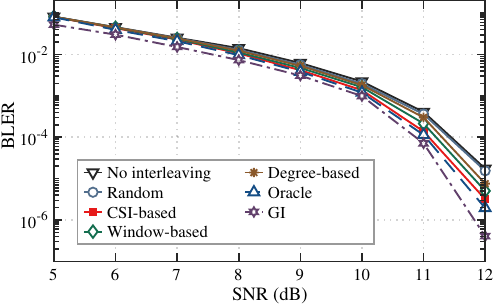}
        \label{fig:bler_n792_nmse10}
    }
    \caption{BLER performance of the reliability-aware interleaving
    schemes and benchmark methods at the reported effective-channel NMSE
    levels.}
    \label{fig:bler_compare}
\end{figure}

We evaluate the BLER performance of the proposed schemes at the reported
effective-channel NMSE levels, as shown in Fig.~\ref{fig:bler_compare}.
Within each setting, all GI-free schemes use the same code, AFDM frame,
channel realizations, receiver, and decoder, and differ only in their
coded-bit permutations. The degree-based benchmark retains the INR-based position ordering of
the CSI-based scheme but replaces the P-EXIT sub-block ranking with an
ascending VN-degree ranking. Lower-degree sub-blocks are therefore
mapped first to higher-INR positions, with equal-degree ties resolved
using a fixed-seed pseudorandom order.
The oracle-position baseline uses the actual post-equalization
inverse-SINR ordering while retaining the P-EXIT sub-block ranking,
thereby isolating the effect of position-ranking accuracy.

Across all three settings,
the CSI-based metric scheme achieves the lowest BLER among the non-oracle
GI-free schemes and approaches the oracle-position baseline, while the
instantaneous-CSI-free window scheme, denoted as Window-based in the
figures, also consistently outperforms no interleaving, random
interleaving, and degree-based interleaving. As shown in
Fig.~\ref{fig:bler_compare}(a), at a BLER of \(10^{-3}\),
the two proposed schemes provide
approximately \(0.9\) and \(0.7\) dB gains over no interleaving,
respectively. Their performance ordering is preserved when the coded
data-symbol length is doubled and when the effective-channel NMSE is
reduced from \(-8\) to \(-10\) dB. A lower NMSE improves all schemes
but narrows the relative interleaving gain as the position-dependent
reliability imbalance becomes less pronounced.

The gains over random interleaving highlight the benefit of
reliability-aware matching. With the INR-based position priorities
fixed, the additional gains over degree-based interleaving
demonstrate the effectiveness of the P-EXIT robustness ranking.
In addition, with the same P-EXIT ranking, the window scheme
already yields substantial BLER gains, while the CSI-based
scheme provides further gains by adapting position priorities
to the channel-dependent INR pattern.

\begin{figure}[!t]
    \centering
    \subfloat[\color{black}
        BG1, \(Z=36\), \(R=1/3\), \(N=1191\),
        \(L=3\), \(P=12\), \(l_{\max}=12\), and
        \(k_{\max}=5\).
    ]{
        \includegraphics[
            width=0.58\linewidth,
            pagebox=cropbox
        ]{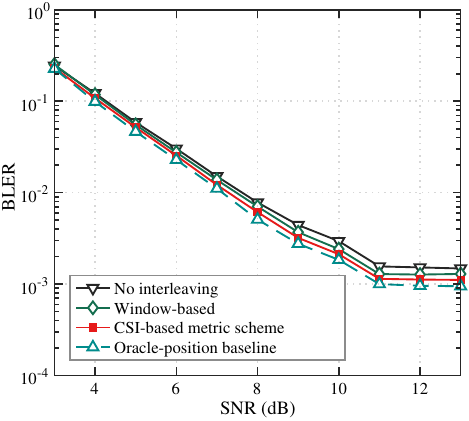}
        \label{fig:practical_estimator_a}
    }\\[0.5em]
    \subfloat[\color{black}
        BG1, \(Z=72\), \(R=2/5\), \(N=1984\),
        \(L=4\), \(P=12\), \(l_{\max}=12\), and
        \(k_{\max}=5\).
    ]{
        \includegraphics[
            width=0.58\linewidth,
            pagebox=cropbox
        ]{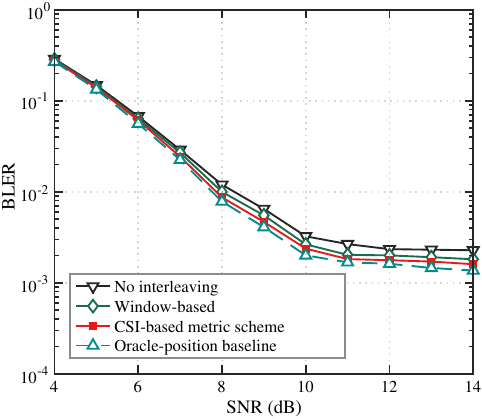}
        \label{fig:practical_estimator_b}
    }
    \caption{BLER performance with channel-estimation errors generated
    by a practical multi-pilot AFDM channel estimator. Both configurations
    use QPSK, an aggregate pilot-to-data-symbol energy ratio of \(30\) dB, and no
    data-aided estimator refinement.}
    \label{fig:practical_estimator_bler}
\end{figure}

To evaluate the performance under practical channel estimation,
we also consider the multi-pilot AFDM estimator proposed in~\cite{ref15}
with the coded AFDM link, using its pilot-only initialization
without data-aided refinement. Unlike the simulations at prescribed
NMSE levels, no target-NMSE normalization is applied to the resulting
estimation errors. The BLER performance for two configurations that
differ in pilot number, code rate, lifting factor, and coded block
length is presented in Fig.~\ref{fig:practical_estimator_bler}.
The effective-channel NMSE obtained in these simulations ranges from approximately \(-11.4\) to \(-9.9\) dB.
At an SNR of \(10\) dB, the CSI-based scheme achieves BLER reductions
of approximately \(28\%\) and \(27\%\) over the baseline without
interleaving in Figs.~\ref{fig:practical_estimator_bler}(a)
and~\ref{fig:practical_estimator_bler}(b), respectively, while approaching
the performance of the oracle-position baseline.
The Window-based scheme achieves corresponding reductions of
approximately \(18\%\) and \(19\%\) without instantaneous-CSI feedback.
These improvements, together with the positive rank correlations in
Table~\ref{tab:inr_rank_agreement}, show the effectiveness of the
proposed reliability matching under the considered practical
channel-estimation conditions.

To evaluate finite-rate feedback for the CSI-based scheme, we consider
the four-path link setting as in Fig.~\ref{fig:bler_compare}(b).
The receiver quantizes the estimated sparse-path CSI, which the
transmitter uses to reconstruct the INR-based position ranking. A representative
CSI report contains an 8-bit update identifier for the CSI report
and its associated permutation, a 16-bit CRC, a 6-bit common
channel-norm field, and four 13-bit path records, yielding a total
payload of \(82\) bits. Each path record uses 3, 4, 3, and 3 bits
for delay, Doppler shift, relative magnitude, and phase, respectively.
At an SNR of \(8\) dB, this feedback configuration retains a
Spearman correlation of \(0.9501\) with the unquantized ranking,
as reported in Table~\ref{tab:csi_feedback_quantization}.
The unquantized case uses the
same imperfect channel estimate and serves as an ideal-feedback
reference rather than assuming perfect CSI. Thus, coarse path-parameter
quantization preserves most of the position-priority information required
by the interleaver.

\begin{table}[!t]
    \color{black}
\centering
\footnotesize
\caption{CSI-feedback overhead and ranking preservation.}
\label{tab:csi_feedback_quantization}
\renewcommand{\arraystretch}{1.12}
\setlength{\tabcolsep}{3.5pt}
{\color{black}
\begin{tabular*}{\columnwidth}{
    @{\extracolsep{\fill}}
    p{0.35\columnwidth}
    p{0.23\columnwidth}
    cc
    @{}
}
\toprule
Scheme & CSI representation & Bits/update & Spearman \\
\midrule
CSI-based metric
(unquantized CSI)
& Floating-point CSI
& -- & 1.000 \\

CSI-based metric
(coarse feedback)
& Four quantized paths
& 82 & 0.9501 \\
\bottomrule
\end{tabular*}

\vspace{1mm}
\begin{minipage}{\columnwidth}
\footnotesize
Spearman correlation is evaluated against the ranking
obtained from unquantized CSI.
\end{minipage}
}
\end{table}

\begin{figure}[!t]
    \centering
    \subfloat[\color{black}\(N_{\mathrm d}=396\).]{
        \includegraphics[
            width=0.64\linewidth,
            pagebox=cropbox,
            trim=0pt 1pt 0pt 12pt,
            clip
        ]{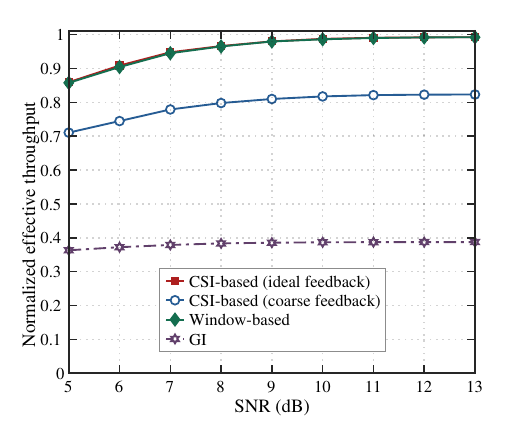}
        \label{fig:throughput_n396}
    }\\[0.5em]
    \subfloat[\color{black}\(N_{\mathrm d}=792\).]{
        \includegraphics[
            width=0.64\linewidth,
            pagebox=cropbox,
            trim=0pt 1pt 0pt 12pt,
            clip
        ]{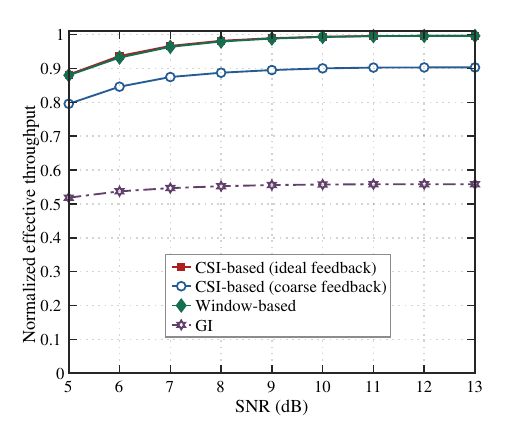}
        \label{fig:throughput_n792}
    }
    \caption{Comparison of the normalized effective throughput for the proposed CSI-based and Window-based schemes and the GI-based baseline.}
    \label{fig:throughput_compare}
\end{figure}

To compare link reliability and resource consumption on a common basis,
the normalized effective throughput is considered, i.e.,
{\color{black}
\begin{equation}
T_{\mathrm{eff}}
=
\frac{N_{\mathrm d}}
     {N_{\mathrm d}+L+N_{\mathrm{oh}}}
\bigl(1-\mathrm{BLER}\bigr),
\end{equation}
}
where \(N_{\mathrm{oh}}\) denotes the scheme-dependent resource overhead
beyond the \(L\) pilots and is set to zero when no additional resource is
counted. We next compare the normalized effective throughput under the link
settings of Figs.~\ref{fig:bler_compare}(a)
and~\ref{fig:bler_compare}(b). As shown in
Fig.~\ref{fig:throughput_compare}, the coarse-feedback curve includes the
overhead of one \(82\)-bit CSI update per frame, assuming that each
equivalent resource carries one control bit. The GI-based scheme instead
requires \(2QL=624\) guard symbols. Although GI protection achieves the
lowest BLER, its guard-symbol overhead substantially limits the effective
throughput. The CSI-based scheme retains a clear throughput advantage even
after accounting for per-frame feedback, while the Window-based scheme
additionally eliminates instantaneous-CSI feedback.

We further evaluate the performance of the proposed schemes with
higher-order modulation using Gray-labeled 16-ary quadrature
amplitude modulation (16-QAM), as summarized in
Table~\ref{tab:16qam_bler}. Although different bit levels may have
unequal reliabilities, all four bits within each symbol share its
symbol-level priority and retain their mapper-input order without
additional sorting. Compared with the baseline scheme without
interleaving, the CSI-based and Window-based schemes reduce the
BLER by approximately \(14\)--\(15\%\) and \(10\%\), respectively,
across the two SNR points. These results demonstrate that the
proposed symbol-level reliability matching remains effective for
16-QAM without additional intra-symbol optimization.

\begin{table}[!t]
    \color{black}
    \centering
    \caption{BLER comparison of the proposed schemes with
    16-QAM signaling.}
    \label{tab:16qam_bler}
    \footnotesize
    \setlength{\tabcolsep}{4pt}
    \renewcommand{\arraystretch}{1.10}
    \begin{tabular*}{\columnwidth}{
        @{\extracolsep{\fill}}
        p{0.58\columnwidth}
        cc
        @{}
    }
        \toprule
        Interleaving scheme
        & \multicolumn{2}{c}{BLER} \\
        \cmidrule(lr){2-3}
        & \(16\) dB & \(22\) dB \\
        \midrule
        No interleaving
            & 0.06530 & 0.03025 \\
        CSI-based metric scheme
            & \textbf{0.05540} & \textbf{0.02615} \\
        Instantaneous-CSI-free window scheme
            & 0.05835 & 0.02725 \\
        \bottomrule
    \end{tabular*}

    \vspace{1mm}
    \begin{minipage}{\columnwidth}
        \footnotesize
        The results use BG1, \(Z=48\), \(R=1/3\),
        \(N_{\mathrm d}=792\), three pilots, and four channel paths.
        The aggregate pilot-to-data-symbol energy ratio is \(30\) dB, and the effective-channel NMSE is approximately \(-10.42\) dB.
    \end{minipage}
\end{table}

\section{Conclusion}
\label{6}

This paper proposed a reliability-aware LDPC sub-block interleaving
framework for mitigating residual pilot interference in multi-pilot AFDM
systems. A pilot-cancelled receiver model with component-wise variance
normalization provides the symbol-level INR ordering, while rate-aware
P-EXIT analysis ranks transmitted QC-LDPC sub-blocks by robustness.
Combining these rankings yields CSI-based and instantaneous-CSI-free
window schemes without modifying standard LDPC processing or adding
pilot or guard resources. Simulation results demonstrate the effectiveness of both rankings
for reliability matching and show consistent BLER improvements
under controlled and practical estimation errors, including for
16-QAM transmission. At a BLER of \(10^{-3}\), the
two schemes provide SNR gains of up to \(0.9\) and \(0.7\) dB over no
interleaving, respectively. Both schemes achieve higher normalized effective throughput than GI-based protection, even after conservative feedback accounting for the CSI-based realization.

\end{document}